\pdfoutput=1
\RequirePackage{expl3}
\documentclass[sigconf, nonacm]{acmart}
\usepackage{textcomp}
\usepackage{xspace}
\usepackage{siunitx}
\usepackage{multirow}
\usepackage{array}
\usepackage{tabularx}
\usepackage{cleveref}
\usepackage[normalem]{ulem}
\usepackage{subcaption}
\usepackage{threeparttable}
\usepackage{tikz}
\usepackage{enumitem}

\usetikzlibrary{positioning,arrows.meta,shapes.geometric,fit,matrix,calc}
\usepackage[ruled,vlined,linesnumbered]{algorithm2e}
\usepackage{pgfplots}
\pgfplotsset{compat=1.16}
\newcommand{\sys}{CERCL\xspace}                 

\newcommand{\base}{\texttt{CERCL-0}\xspace}    
\newcommand{\sysfinal}{$\texttt{CERCL}^\star$\xspace}  

\newcommand{\code}[1]{\texttt{#1}}

\newcommand{\none}{\code{NONE}\xspace} 

\newcommand{\fMetZ}{\code{MET-Z}\xspace}   
\newcommand{\fMetR}{\code{MET-R}\xspace}   
\newcommand{\fMetS}{\code{MET-S}\xspace}   
\newcommand{\fMetC}{\code{MET-C}\xspace}   
\newcommand{\fTrcH}{\code{TRC-H}\xspace}   
\newcommand{\fTrcG}{\code{TRC-G}\xspace}   
\newcommand{\fTrcL}{\code{TRC-L}\xspace}   
\newcommand{\fTrcA}{\code{TRC-A}\xspace}   
\newcommand{\fLogT}{\code{LOG-T}\xspace}   
\newcommand{\fLogR}{\code{LOG-R}\xspace}   
\newcommand{\fLogF}{\code{LOG-F}\xspace}   
\newcommand{\fLogB}{\code{LOG-B}\xspace}   

\newcommand{\mMet}{\code{MET}\xspace}
\newcommand{\mTrc}{\code{TRC}\xspace}
\newcommand{\mLog}{\code{LOG}\xspace}

\newcommand{\asmLead}{\code{U-BASE}\xspace}      
\newcommand{\asmTail}{\code{U-EARLY}\xspace}     
\newcommand{\asmFlat}{\code{S-BASE}\xspace}      
\newcommand{\asmTopo}{\code{S-TOPO}\xspace}      
\newcommand{\asmMask}{\code{S-MASK}\xspace}      
\newcommand{\asmGroup}{\code{S-GROUP}\xspace}    
\newcommand{\asmInline}{\code{S-GRAPH}\xspace}   
\newcommand{\asmFuse}{\code{S-RANK}\xspace}      

\newcommand{\cueLit}{\code{HEUR}\xspace}          
\newcommand{\cueMine}{\code{MINE}\xspace}         
\newcommand{\cueMineDuo}{\code{MINE-2X}\xspace}   
\newcommand{\cueMineAll}{\code{MINE-ALL}\xspace}  
\newcommand{\cueMineG}{\code{MINE-G55}\xspace}    

\newcommand{\scThink}{\code{THINK}\xspace}    
\newcommand{\scSteps}{\code{STEPS}\xspace}    
\newcommand{\scCite}{\code{CITE}\xspace}      
\newcommand{\scVerify}{\code{VERIFY}\xspace}  
\newcommand{\scWalk}{\code{WALK}\xspace}      
\newcommand{\scTriage}{\code{TRIAGE}\xspace}  
\newcommand{\scRot}{\code{ROT}\xspace}        

\newcommand{\amet}{a_\texttt{MET}\xspace}  
\newcommand{\atrc}{a_\texttt{TRC}\xspace}  
\newcommand{\alog}{a_\texttt{LOG}\xspace}  

\Crefname{algocf}{Algorithm}{Algorithms}

\newcommand{\basecand}{\textsuperscript{$\circ$}}
\newcommand{\stitle}[1]{\vspace{0.4mm}\noindent{\bf #1.}}

\newenvironment{tablestack}{\begin{origtable}[t]\captionsetup{skip=4pt}\renewenvironment{table}[1][]{}{}}{\end{origtable}}

\begin{document}

\title{CERCL: Offline Context Engineering for Single-Inference Root Cause Localization in Microservices}

\author{Yifang Tian}
\affiliation{%
  \department{Department of Electrical and Computer Engineering}
  \institution{University of Toronto}
  \city{Toronto}
  \country{Canada}}
\email{yifang.tian@mail.utoronto.ca}

\author{Yiran Li}
\authornote{Corresponding author.}
\affiliation{%
  \department{Department of Electrical and Computer Engineering}
  \institution{University of Toronto}
  \city{Toronto}
  \country{Canada}}
\email{one.li@utoronto.ca}

\author{Ruiwu Liu}
\affiliation{%
  \department{Department of Electrical and Computer Engineering}
  \institution{University of Toronto}
  \city{Toronto}
  \country{Canada}}
\email{rev.liu@mail.utoronto.ca}

\author{Yifeng He}
\affiliation{%
  \department{Department of Electrical and Computer Engineering}
  \institution{University of Toronto}
  \city{Toronto}
  \country{Canada}}
\email{yifeng.he@mail.utoronto.ca}

\author{Hans-Arno Jacobsen}
\affiliation{%
  \department{Department of Electrical and Computer Engineering}
  \institution{University of Toronto}
  \city{Toronto}
  \country{Canada}}
\email{jacobsen@eecg.toronto.edu}

\begin{abstract}
Root cause localization (RCL) identifies the service, pod, or node responsible for a microservice incident and is a core component of automated AIOps pipelines for web services. LLM-based RCL faces two key challenges: keeping per-incident inference costs low and transferring diagnostic capabilities to new systems without additional labeled incidents or system-specific tuning. Existing agentic approaches require multiple LLM calls per incident, whereas single-call methods rely on manually constructed contexts or optimize only the instruction text. We present \sys, a systematic context engineering framework for single-inference RCL that uses one call to a frozen LLM per incident, making context design central to diagnostic accuracy. In the offline stage, \sys represents the context through five typed design decisions—telemetry analyzers, modality sequence, prompt layout, auxiliary guidance, and reasoning instruction—and optimizes them sequentially using labeled incidents from existing systems, accepting changes only when a paired significance test on validation incidents indicates improvement. In the online stage, the selected configuration is fixed and applied to each incident with a single LLM call. Across four held-out test sets, including two benchmarks unseen during selection, \sys achieves a mean reciprocal rank (MRR) of $0.596$ using $12.8$K tokens per incident on a shared backbone, outperforming the strongest non-fine-tuned baseline by $0.125$ MRR. It also uses fewer tokens and less time than all agentic baselines, and transfers without retuning to nine LLM backbones, seven of which were not used in selection. Ablations show that how the telemetry evidence is represented matters more than how the model is instructed to reason. For web services, the per-incident context of an LLM can thus be engineered offline, tested on held-out incidents, and deployed as a versioned configuration.
\end{abstract}

\keywords{root cause localization, microservices, AIOps, observability, large language models, context engineering}

\maketitle

\section{Introduction}\label{sec:intro}

Web applications and online services increasingly run on microservice systems, which decompose software into hundreds of independently deployed services that communicate through network calls~\cite{zhang2024microservicesurvey}. A fault in one service propagates along service dependencies, so the service that raises the first alert is often not the service that caused the incident~\cite{aegislab2026,fang2025rcasurvey}. Root cause localization (RCL) ranks candidate services, pods, or nodes by their likelihood of being the incident origin, using metric time series, distributed traces, and logs~\cite{pham2025rcaeval,zhanglongAIOPS2025}, and is a core step of AIOps platforms~\cite{fang2025rcasurvey,zhanglongAIOPS2025}.

Automated AIOps pipelines increasingly use large language models (LLMs) for this step: an alert opens an incident, and the LLM ranks suspect components before an engineer is paged~\cite{ahmed2023recommending,chen2024automatic}. Running an LLM on the large alert volume of web infrastructure imposes two requirements. First, the step runs on every incident, so its per-incident cost and latency must stay low and predictable. Second, the same step must work across systems that differ in architecture, naming, and telemetry, including newly deployed systems that have no labeled incidents for fine-tuning (\Cref{sec:setting}).

Existing RCL methods do not meet both requirements. Non-LLM methods~\cite{li2022causal,baro2024,torai,lee2023eadro} are cheap but use little of the semantic content in logs and identifiers. Agentic LLM methods~\cite{openrca2025,foa2025,mABC2025,zhong2026LocaleXpert,tian2025gala} issue many model calls per incident, and their cost and accuracy vary with the agent trajectory and the backbone (\Cref{tab:backbone-baselines}). Single-prompt LLM methods~\cite{chen2024automatic,goel2025earco} use one or two calls per incident but retrieve labeled past incidents, which a new system lacks. Fine-tuned methods~\cite{foundroot2026,thinkfl2025} adapt model parameters using labeled incidents, introducing backbone-specific training costs and potential generalization challenges on unseen systems.

A single inference with a frozen LLM meets the cost requirement by construction: every incident costs one call, and its latency does not depend on how many steps an agent takes. The second requirement then becomes a \emph{context engineering} problem~\cite{mei2025contextengineeringsurvey}. With one call and fixed weights, the context determines the diagnosis: which telemetry evidence the model sees, how that evidence is summarized and arranged, and how the model is asked to reason over it. Small prompt edits can shift LLM accuracy substantially~\cite{salinas2024butterfly,halil2025llmshots}, yet existing one-shot RCL prompts are hand-built~\cite{ahmed2023recommending,zhang2024automated,chen2024automatic}, and automatic prompt optimizers~\cite{ramnath2025apo,goel2025earco} rewrite only the instruction text and leave the telemetry evidence fixed.

Engineering this context systematically is challenging for three reasons. First, the design space is large and coupled: our candidates already form $62{,}976$ configurations, and later decisions operate on the output of earlier ones. Second, measured gains are noisy: with a few hundred labeled incidents, a new modality order and literature-derived guidance both improve development accuracy, but their gains are not significant on disjoint validation incidents (\Cref{app:selection}). Third, the context must transfer to systems that were not available offline, and a change that helps one system can hurt another: adding trace evidence to metrics and logs helps two development benchmarks but hurts the third (\Cref{tab:dd-d2-full}).

\begin{figure}[t]
    \centering
    \centerline{
        \includegraphics[width=\columnwidth]{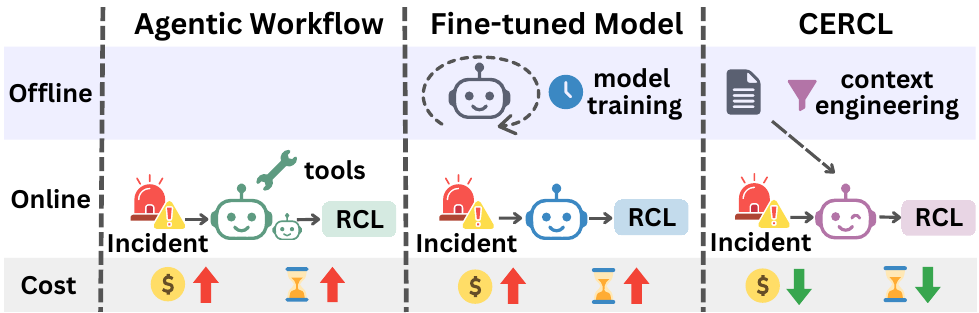}
    }
    \caption{Comparison of LLM-based RCL workflows. Agentic methods iterate LLM and tool calls per incident, and fine-tuned models train weights offline. \sys develops the context configuration offline with validation tests on labeled incidents, then runs RCL with one LLM call using the selected configuration.}
    \vspace{-3mm}
    \label{fig:sircl_comparision}
\end{figure}

We present \sys\ (\underline{C}ontext \underline{E}ngineering for \underline{R}oot \underline{C}ause \underline{L}ocalization), a systematic context engineering framework for single-inference RCL (\Cref{fig:sircl_comparision}). In an offline stage, \sys defines the context by five typed design decisions: the telemetry analyzer per modality, the modality sequence, the prompt layout, auxiliary guidance, and the reasoning instruction. Each decision has a finite candidate set drawn from published RCL mechanisms and prompting strategies. A sequential search changes one decision at a time in the data-flow order of the pipeline, screens candidates on development incidents, and accepts a change only if a paired one-sided test on disjoint validation incidents shows improvement over the incumbent. Each accepted change is therefore traced to one named variable and its validation $p$-value. In the online stage, the resulting configuration, \sysfinal, is locked and diagnoses every incident with one call, on the systems used offline and, without retuning, on new systems and backbones. Labeled incidents are used only offline to accept or reject changes. Unlike in fine-tuning or retrieval-based prompting, they never update weights or enter prompts, so a new system can use \sysfinal before it has any labels.

Experiments on four held-out test sets from two web applications show that the engineered context is accurate, cheap, and stable. With an open-weight 9B backbone, \sysfinal reaches a macro-average mean reciprocal rank (MRR) of $0.596$ and improves over the strongest single-prompt, non-LLM, and agentic baselines by $0.125$, $0.129$, and $0.144$ MRR, respectively; the LLM call adds $0.120$ MRR over non-LLM fusion of the same analyzer evidence. It uses one call per incident, against $6$ to $49$ for agentic workflows, and fewer tokens than every LLM-based baseline. Without retuning, the locked configuration transfers to two benchmarks built on a system unseen during selection and to nine LLM backbones, seven of which were not used in selection. On the three backbones where we also run the agentic baselines, its MRR varies within $0.037$, whereas theirs varies by up to $0.286$. Its one-time offline stage uses under a third of the training tokens of either fine-tuned baseline (\Cref{tab:release-cost}).

Our contributions are:
\begin{enumerate}[leftmargin=*]
    \item We formulate systematic context engineering for single-inference RCL, with an offline stage that engineers the context on labeled incidents and an online stage that applies it with one call per incident (\Cref{sec:formulation}).
    \item We introduce \sys, a typed context design space for multimodal telemetry, and a validation-based sequential search that produces a stable and traceable configuration (\Cref{sec:rcl}).
    \item On four held-out test sets, the locked configuration reaches the best macro-average MRR ($0.596$), $0.125$ above the strongest of $17$ compared baselines, with one call and fewer tokens than every LLM-based baseline. Without retuning, it reaches $0.572$ to $0.654$ MRR on nine backbones, and our ablation shows that how the telemetry evidence is represented matters more than how the model is instructed to reason (\Cref{sec:results}).
\end{enumerate}

\section{Preliminaries}\label{sec:setting}

\stitle{Motivating example}
Consider a company whose on-call engineers maintain several microservice systems with different architectures. Engineers A, B, and C use an LLM to diagnose the large volume of alerts these systems raise, so each diagnosis must fit a small token budget. Engineer A pastes only the error logs into the prompt, so the model ranks the services that log errors, which may be the callers of the faulty service rather than the service itself. Engineer B pastes all available telemetry into the prompt, which soon exhausts the token budget, and the model often answers incorrectly. Engineer C, who has more experience, extracts key evidence from metrics, traces, and logs, adds specific reasoning cues, and obtains the correct root cause from a single query. These contrasting outcomes highlight the importance of context engineering for accurate and cost-efficient diagnosis, yet relying on individual expertise to construct effective prompts is labor-intensive and difficult to scale across systems. We aim to construct such a prompt systematically: an offline stage determines how the prompt is built from the telemetry, and each incident is then diagnosed with one query.

\stitle{Microservice RCL}
When a monitoring alert fires on a service-level indicator, such as latency, error rate, or throughput, the pipeline opens an incident $I=(\mathcal{M},\mathcal{T},\mathcal{L})$ that contains the metric time series $\mathcal{M}$, distributed traces $\mathcal{T}$, and logs $\mathcal{L}$ in an analysis window around the alert time, together with a pre-incident baseline for the same signals. Each benchmark provides the alert time and both windows. The diagnosis step returns a ranking $R$ over the candidate set $V$ of services, pods, or host nodes, depending on the granularity of the ground-truth labels. The goal is to rank the ground-truth root cause $r\in V$ as high as possible.

\section{Context Engineering for Single-Inference Root Cause Localization}
\label{sec:rcl}

\sys engineers the context of a single frozen-model call in two stages. In the offline stage, it selects a configuration $\Theta$ from labeled incidents; in the online stage, the locked configuration builds one prompt per incident. Hand-built prompts can only be compared by trial and error, and free-text prompt rewrites do not show which part of the prompt caused a gain. \sys therefore expresses every context choice as a design variable with a finite candidate set, so two configurations differ in named variables and each change can be tested in isolation.
\Cref{sec:formulation} formulates the problem and the single-inference pipeline that a configuration instantiates, \Cref{sec:design-space} defines the candidate sets of the five design decisions, and \Cref{sec:initial-design,sec:sequential-selection} describe the initial configuration and the sequential search that selects \sysfinal. 

\begin{figure*}[t]
\centering
\includegraphics[width=\textwidth]{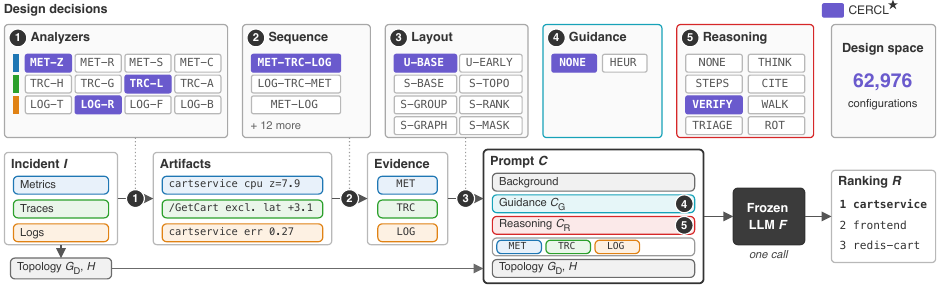}
\vspace{-5mm}
\caption{Context design space of \sys. Top: candidate sets of the five design decisions, numbered in search order. Bottom: the online pipeline, where each number marks the step that the decision controls. Filled boxes mark the \sysfinal choices.}
\label{fig:design-space}
\vspace{-2mm}
\end{figure*}

\subsection{Problem Formulation and Pipeline}
\label{sec:formulation}\label{sec:pipeline}

\stitle{Single-inference RCL}
In the single-inference setting, the diagnosis step issues exactly one call to a frozen LLM $\mathcal{F}$, with no tool calls, follow-up turns, retrieval of past incidents, or weight updates. The call must therefore receive all information the model uses, so the pipeline compiles heterogeneous telemetry and system structure into one prompt (bottom of \Cref{fig:design-space}). Given an incident $I=(\mathcal{M},\mathcal{T},\mathcal{L})$ (\Cref{sec:setting}), deterministic preprocessing derives the structural context, namely the service dependency graph $\mathcal{G}_D$ from traces and, when available, the deployment hierarchy $\mathcal{H}$ that maps services to pods and pods to host nodes. Raw telemetry does not fit in a context window, so one analyzer per modality reduces it to compact metric, trace, and log artifacts $E_{\mathrm{MET}}$, $E_{\mathrm{TRC}}$, and $E_{\mathrm{LOG}}$. A modality sequence $\mathrm{Seq}$ selects and orders these artifacts, and a layout $\mathrm{Layout}$ arranges them with the structural context into a prompt body $B$. The prompt $C$ adds optional auxiliary guidance $C_{\mathrm{G}}$ and an optional reasoning instruction $C_{\mathrm{R}}$ to $B$ (\Cref{fig:prompt-example} shows an example). The model is queried once, and its output is parsed into the ranking $R=\mathrm{Parse}\big(\mathcal{F}(C_\Theta(I))\big)$, where the configuration
\[
\Theta = \big(\amet,\, \atrc,\, \alog,\, \mathrm{Seq},\, \mathrm{Layout},\, C_{\mathrm{G}},\, C_{\mathrm{R}}\big)
\]
assigns a value to every design variable, and $\mathcal{S}$ is the set of all configurations (\Cref{sec:design-space}). Because the model can rank a root cause first only if an analyzer exposes it as anomalous, the analyzers are part of $\Theta$ rather than fixed preprocessing. The framework extends to more analyzers by adding candidates, and to agentic workflows by using the selected context as their first prompt.

\stitle{Context engineering}
Let $\mu(R,r)$ score a ranking $R$ against the root cause $r$, for example by reciprocal rank. The offline stage selects
\begin{equation}
\Theta^\star \in \arg\max_{\Theta\in\mathcal{S}}\; \mathbb{E}_{(I,r)}\Big[\mu\Big(\mathrm{Parse}\big(\mathcal{F}(C_\Theta(I))\big),\,r\Big)\Big],
\label{eq:objective}
\end{equation}
where the expectation is over incidents of the target systems and is estimated only from labeled development and validation incidents $\mathcal{D}_{\mathrm{dev}}\cup\mathcal{D}_{\mathrm{val}}$. These incidents decide which configurations are kept, but never update weights or enter prompts. In the online stage, $\Theta^\star$ is locked and applied unchanged to every incident, including incidents of systems and backbones not used offline. A new system without labeled incidents uses $\Theta^\star$ as its default context and can rerun the offline stage once it accumulates labels. Context changes that need labels from the target system, such as diagnostic rules mined from its failed predictions, are outside this setting (\Cref{sec:additional-analysis}).

\subsection{Context Design Space}
\label{sec:design-space}

The design space is the Cartesian product of one finite candidate set per variable. The analyzer, layout, guidance, and reasoning candidates cover mechanisms from prior RCL systems and LLM prompting strategies, and the modality sequences enumerate all ordered non-empty sequences of the three artifacts.

\begin{table}[t]
\centering
\caption{Candidate space for telemetry analyzers.}
\label{tab:rq1-estimators}
\footnotesize
\renewcommand{\arraystretch}{1.12}
\setlength{\tabcolsep}{4pt}
\begin{tabularx}{\columnwidth}{@{}l X c@{}}
\toprule
Analyzer & Mechanism & Ref. \\
\midrule
\multicolumn{3}{@{}l}{\emph{Metric analyzers}} \\
\fMetZ & Per-metric moving-window z-score at the trace-derived anomaly time & \cite{thinkfl2025}\\
\fMetR & Robust per-metric z-score from the median and inter-quartile range & \cite{baro2024}\\
\fMetS & Per-service severity: peak $|z|$ per metric, summed over the service & \cite{torai}\\
\fMetC & Marginal $\chi^2$ dependence of each metric on the fault nodes & \cite{rcd}\\
\midrule
\multicolumn{3}{@{}l}{\emph{Trace analyzers}} \\
\fTrcH & Per-operation latency-percentile and status histograms, fault vs.\ baseline & \cite{torai}\\
\fTrcG & Call graph with edges weighted by call count and mean duration & \cite{microdig}\\
\fTrcL & Spans ranked by exclusive-latency and call-count log-fold change vs.\ baseline & \cite{tracediag2024}\\
\fTrcA & Per-operation support, confidence, and Jaccard association with failed traces & \cite{tracerca}\\
\midrule
\multicolumn{3}{@{}l}{\emph{Log analyzers}} \\
\fLogT & Per-service Drain-template frequencies over the fault window & \cite{torai}\\
\fLogR & Per-service error-keyword rate against a pre-incident baseline & \cite{aegislab2026}\\
\fLogF & Per-service error-line counts with top-$K$ frequent tokens & \cite{pdiagnose}\\
\fLogB & Content filter that drops low-information Drain templates & \cite{drain}\\
\bottomrule
\end{tabularx}
\end{table}

\stitle{Telemetry analysis}
An analyzer maps the raw telemetry of one modality to a compact artifact, so it determines which signals reach the model before any later decision is applied. Each modality has four candidates (\Cref{tab:rq1-estimators}), named by a modality prefix and a mechanism suffix, for example \fMetZ, \fTrcL, and \fLogR. Within each modality, the candidates range from less-processed distributions and structures, such as latency or template histograms and the weighted call graph, to fully reduced per-candidate anomaly scores, such as z-scores, exclusive-latency ranks, and error-rate deltas. Each analyzer follows a published mechanism with a shared output interface, so the comparison varies how much aggregation is applied before the model reads the evidence.

\stitle{Modality sequencing}
A sequence $S$ is a non-empty ordered sequence over $\{\mathcal{M}, \mathcal{T}, \mathcal{L}\}$, so it specifies both which artifacts enter the prompt and their relative order. We enumerate all 15 sequences (3 single-, 6 two-, and 6 three-modality).

\begin{figure}[t]
    \centering
    \centerline{\includegraphics[width=\columnwidth]{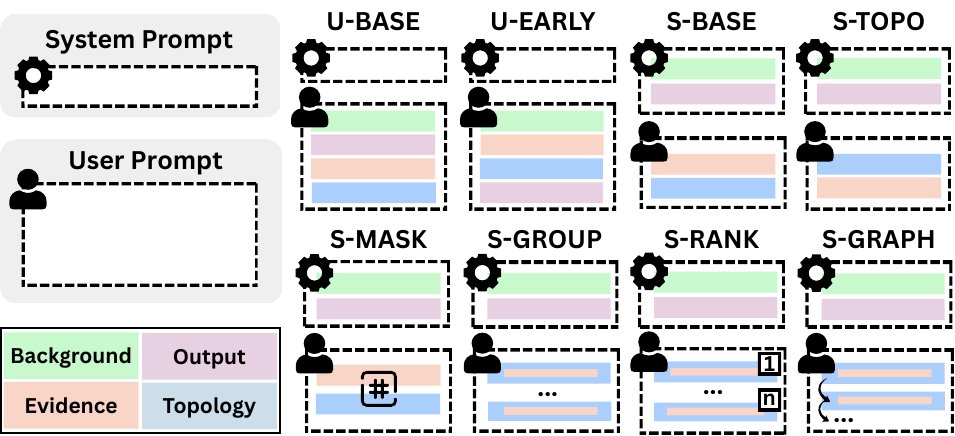}}
    \caption{Candidate space for prompt layout ($\mathrm{Layout}$).}
    \label{fig:d3_format}
    \vspace{-2mm}
\end{figure}

\stitle{Prompt layout}
$\mathrm{Layout}$ arranges the evidence and structural context within the single call, including whether background and output instructions are placed in the system prompt or with the incident context in the user prompt. We compare eight layouts (\Cref{fig:d3_format}). The two \code{U-*} layouts place all content in the user prompt: \asmLead puts background and output instructions first, followed by the evidence and topology $(\mathcal{G}_D, \mathcal{H})$, and \asmTail moves the evidence before the output instruction. The \code{S-*} layouts place background and output instructions in the system prompt. \asmFlat keeps evidence before topology, and \asmTopo exchanges them. \asmGroup groups evidence by service, \asmFuse orders service blocks by a fused ranking of the analyzer outputs, and \asmInline arranges service evidence along the dependency graph. Finally, \asmMask replaces service, pod, and node identifiers with opaque tokens, which measures how much the model relies on human-readable names.

\stitle{Auxiliary guidance}
$C_{\mathrm{G}}$ is optional guidance text inserted after the background, which adds case-agnostic diagnostic heuristics while the telemetry evidence stays fixed. The default \none leaves it empty. \cueLit adds heuristics that Claude-Opus-4.7 distills from recent RCL papers~\cite{foa2025,zhong2026LocaleXpert,openrca2025,thinkfl2025}. Guidance mined from labeled predictions on the target benchmark is not eligible, because it uses ground-truth outcomes; \Cref{sec:additional-analysis} evaluates it separately.

\stitle{Reasoning instruction}
$C_{\mathrm{R}}$ replaces the default output instruction and specifies how the model reasons before returning the ranking. It adds no model calls; any extra cost appears only as additional tokens in the same response. We compare seven instructions against the default \none, which requests the ranking directly (\Cref{tab:rq5-scaffold-lib}).

\begin{table}[t]
\centering
\caption{Candidate space for reasoning instruction $C_R$. }
\label{tab:rq5-scaffold-lib}
\footnotesize
\renewcommand{\arraystretch}{1.12}
\setlength{\tabcolsep}{4pt}
\begin{tabularx}{\columnwidth}{@{}l X c@{}}
\toprule
Instruction & Mechanism & Ref. \\
\midrule
\none & Emits the ranking directly & - \\
\scThink & Applies vanilla chain-of-thought instruction before answering & \cite{wei2022chain} \\
\scSteps & Walks through the metrics and logs, reasons about propagation through topology, reflects on
origin-vs-symptom evaluation & \cite{foundroot2026}\\
\scCite & Supports each ranked service with quoted telemetry, allowing no ungrounded guesses & \cite{tian2025gala}\\
\scVerify & Drafts a ranking, poses two evidence-answerable questions about the top candidate, answers them, then revises the ranking or justifies keeping it & \cite{dhuliawala2024chain}\\
\scWalk & Seeds root-cause hypotheses at the anomalous services, then walks at most two hops along the call graph for validation & \cite{tian2025gala}\\
\scTriage & Classifies the fault into a coarse class, then follows a class-specific checklist of standard operating procedures & \cite{foa2025}\\
\scRot & Reasons over the trace while gathering metric evidence to form and iteratively refine a root-cause hypothesis & \cite{thinkfl2025}\\
\bottomrule
\end{tabularx}
\end{table}

\subsection{Search Space and Initial Design}
\label{sec:initial-design}

The analyzers and the modality sequence are coupled: if a sequence contains only a subset of modalities, only the analyzers for those modalities affect the prompt. The analyzer--sequence choices therefore contribute $3\cdot4 + 6\cdot4^2 + 6\cdot4^3 = 492$ effective configurations, and with 8 layouts, 2 guidance options, and 8 reasoning instructions, the design space contains $492 \times 8 \times 2 \times 8 = 62{,}976$ configurations. Evaluating a configuration takes one LLM call per labeled incident, so exhaustive enumeration would take tens of millions of calls.

The search starts from a deliberately simple configuration $\Theta_0$, denoted by \base. It uses the analyzers \fMetS, \fTrcH, and \fLogT, all adapted from the non-LLM RCL method TORAI~\cite{torai}, includes all three modalities in the order \mMet--\mTrc--\mLog, and sets $\mathrm{Layout}=\asmLead$, $C_G=\none$, and $C_R=\none$. \base is a coherent vanilla prompt rather than an optimized starting point, and the search replaces one of its values only with statistical support.

\subsection{Sequential Design Selection}
\label{sec:sequential-selection}
\label{sec:design-selection}

Selecting the configuration with the highest development score overfits a few hundred labeled incidents, and a joint search cannot attribute a gain to a single decision. \sys therefore processes the design variables in one ordered pass, $\Pi=(\mathbf{a},\mathrm{Seq},\mathrm{Layout},C_G,C_R)$, where $\mathbf{a}=(\amet,\atrc,\alog)$ is the analyzer group, and separates screening on $\mathcal{D}_{\mathrm{dev}}$ from confirmation on $\mathcal{D}_{\mathrm{val}}$ (\Cref{alg:design-selection}). For the current variable $\theta_k$, each candidate $q\in\mathcal{Q}(\theta_k)$ replaces the incumbent value while all other variables stay fixed. The development score averages $\mu$ over the incidents of each dataset, then over datasets, then over the selection backbones $\mathbb{F}$, so each dataset and backbone has equal weight. If the top-scoring candidate $q^\star$ differs from the incumbent value, it is accepted only if a one-sided paired test on per-incident validation scores, pooled over backbones, gives $p<\alpha$. A more elaborate candidate, such as an explicit reasoning instruction, thus replaces a simple default only when validation supports it. The analyzer group is resolved in one step: each candidate analyzer is scored on its own modality under a fixed prompt, and the three selected analyzers enter $\Theta$ jointly.

\begin{algorithm}[t]
\caption{Sequential design selection in \sys}
\label{alg:design-selection}
\DontPrintSemicolon
\KwIn{Initial configuration $\Theta_0$; ordered variables $\Pi=(\theta_1,\ldots,\theta_K)$ with candidate sets $\mathcal{Q}(\theta_k)$; frozen LLMs $\mathbb{F}$; incidents $\mathcal{D}_{\mathrm{dev}},\mathcal{D}_{\mathrm{val}}$; metric $\mu$; significance level $\alpha$}
\KwOut{Selected configuration $\Theta^\star$}
$\Theta \gets \Theta_0$\;
\For{$k \gets 1$ \KwTo $K$}{
    \ForEach{$q \in \mathcal{Q}(\theta_k)$}{
        $\mathbf{s}^{\mathrm{dev}}_q \gets \mathrm{Eval}\!\left(\Theta[\theta_k \leftarrow q],\mathbb{F},\mathcal{D}_{\mathrm{dev}},\mu\right)$\;
    }
    $q^\star \gets \arg\max_{q \in \mathcal{Q}(\theta_k)} \overline{\mathbf{s}^{\mathrm{dev}}_q}$\;
    \If(\tcp*[f]{validation}){$q^\star \neq \Theta[\theta_k]$}{
        $\Theta' \gets \Theta[\theta_k \leftarrow q^\star]$\;
        $\mathbf{s}^{\mathrm{val}}_{\Theta'} \gets \mathrm{Eval}\!\left(\Theta',\mathbb{F},\mathcal{D}_{\mathrm{val}},\mu\right)$\;
        $\mathbf{s}^{\mathrm{val}}_{\Theta} \gets \mathrm{Eval}\!\left(\Theta,\mathbb{F},\mathcal{D}_{\mathrm{val}},\mu\right)$\;
        $p \gets \mathrm{PairedTest}\!\left(\mathbf{s}^{\mathrm{val}}_{\Theta'},\mathbf{s}^{\mathrm{val}}_{\Theta}\right)$\;
        \If{$p < \alpha$}{
            $\Theta \gets \Theta'$\;
        }
    }
}
\Return{$\Theta$ as $\Theta^\star$}\;
\end{algorithm}

\stitle{Single-variable updates in data-flow order}
Changing one variable per step makes the incumbents before and after an accepted step differ in one named variable, so each accepted change has its own development score and validation $p$-value. A joint or black-box search can reach configurations that a single pass misses, but it cannot attribute its gains to individual decisions and requires many more evaluations. The order $\Pi$ follows the data flow of the pipeline (\Cref{fig:design-space}), because later variables consume the output of earlier ones: the best modality sequence depends on which artifacts the analyzers produce, and the best reasoning instruction depends on the evidence it reasons over. \Cref{sec:search-strategy} compares this order with the reversed order and with an equal-budget random search.

The search evaluates a number of configurations proportional to the sum of the candidate-set sizes rather than their product. Because the pass never revisits a variable, we use it as an interpretable and reproducible search strategy, without claiming that it finds the best configuration in the full space. The final incumbent, \sysfinal, is locked for all held-out benchmarks and backbones.

\section{Evaluation}\label{sec:results}


\begin{table}[t]
\centering
\caption{Microservice incident datasets. F.T.: number of fault types, with all root-cause levels combined.}
\label{tab:pool}
\footnotesize
\setlength{\tabcolsep}{3.5pt}
\renewcommand{\arraystretch}{1.08}
\begin{tabular}{@{}l l c l c c c c@{}}
\toprule
Dataset & Label & Ref. & Root-cause level & F.T. & Dev. & Val. & Test \\
\midrule
RCAEval-OB & R-OB & \cite{pham2025rcaeval} & Service & 6 & 54 & 36 & -- \\
AIOps-2022 & A-22 & \cite{aiops_2022_dataset} & Service/pod/node & 15 & 60 & 40 & 140 \\
AIOps-2025 & A-25 & \cite{aiops_2025_dataset} & Service/pod/node & 18 & 60 & 40 & 240 \\
AegisLab & Aegis & \cite{aegislab2026} & Service & 20 & -- & -- & 100 \\
RCAEval-TT & R-TT & \cite{pham2025rcaeval} & Service & 6 & -- & -- & 90 \\
\bottomrule
\end{tabular}
\end{table}

\begin{table*}[t]
\centering\scriptsize\setlength{\tabcolsep}{2.2pt}\renewcommand{\arraystretch}{0.95}
\caption{RCL performance on test sets. {Best} bold, {second} underlined; fine-tuned LLM results are shown for reference. }
\label{tab:headline}\label{tab:classical-baselines}
\resizebox{\textwidth}{!}{%
\begin{tabular}{@{} l *{18}{c} @{}}
\toprule
& \multicolumn{3}{c}{\textbf{Aegis} (unseen)} & \multicolumn{3}{c}{\textbf{R-TT} (unseen)} & \multicolumn{3}{c}{\textbf{A-22}} & \multicolumn{3}{c}{\textbf{A-25}} & \multicolumn{3}{c}{\textbf{Macro average}} & \multicolumn{3}{c}{\textbf{Per-case cost}} \\
\cmidrule(lr){2-4}\cmidrule(lr){5-7}\cmidrule(lr){8-10}\cmidrule(lr){11-13}\cmidrule(lr){14-16}\cmidrule(l){17-19}
\textbf{Method} & MRR & A@1 & A@3 & MRR & A@1 & A@3 & MRR & A@1 & A@3 & MRR & A@1 & A@3 & MRR & A@1 & A@3 & Time (s) & Tokens & Calls \\
\midrule \multicolumn{19}{@{}l}{\emph{Non-LLM baselines}} \\
CIRCA
& 0.202 & 0.090 & 0.210 & 0.636 & 0.533 & 0.711 & 0.185 & 0.110 & 0.150 & 0.196 & 0.140 & 0.170 & 0.305 & 0.218 & 0.310 & 559.7 & -- & -- \\
RCD
& 0.069 & 0.030 & 0.110 & 0.151 & 0.100 & 0.189 & 0.183 & 0.100 & 0.270 & 0.158 & 0.110 & 0.210 & 0.140 & 0.085 & 0.195 & 47.3 & -- & -- \\
MicroCause
& 0.091 & 0.020 & 0.070 & 0.330 & 0.178 & 0.400 & 0.159 & 0.050 & 0.157 & 0.208 & 0.079 & 0.204 & 0.197 & 0.082 & 0.208 & \textbf{0.4} & -- & -- \\
BARO
& 0.227 & 0.100 & 0.220 & 0.706 & 0.667 & 0.822 & 0.293 & 0.079 & 0.350 & 0.249 & 0.114 & 0.205 & 0.369 & 0.240 & 0.399 & \underline{1.1} & -- & -- \\
HeMiRCA
& 0.355 & 0.240 & 0.370 & 0.322 & 0.211 & 0.344 & 0.329 & 0.250 & 0.340 & 0.289 & 0.200 & 0.320 & 0.324 & 0.225 & 0.344 & 1.5 & -- & -- \\
SimpleRCA
& 0.202 & 0.080 & 0.160 & 0.709 & 0.644 & 0.733 & 0.141 & 0.064 & 0.093 & 0.277 & 0.179 & 0.283 & 0.332 & 0.242 & 0.317 & 5.8 & -- & -- \\
Nezha
& 0.298 & 0.180 & 0.370 & 0.681 & 0.556 & 0.833 & 0.151 & 0.093 & 0.179 & 0.239 & 0.125 & 0.350 & 0.342 & 0.239 & 0.433 & 258.0 & -- & -- \\
PDiagnose
& 0.457 & 0.340 & 0.500 & 0.676 & 0.611 & 0.678 & 0.181 & 0.093 & 0.186 & 0.296 & 0.179 & 0.379 & 0.403 & 0.306 & 0.436 & 105.4 & -- & -- \\
TORAI
& 0.390 & 0.230 & 0.490 & 0.785 & 0.689 & 0.789 & 0.284 & 0.143 & 0.343 & 0.257 & 0.113 & 0.267 & 0.429 & 0.294 & 0.472 & 2.0 & -- & -- \\
Eadro
& 0.504  & 0.350 & 0.590  & 0.699 & 0.622 & 0.722 & 0.324 & 0.214 & 0.343 & \underline{0.340} & 0.213 & 0.400 & 0.467 & 0.350 & 0.514 & 81.6 & -- & -- \\
DiagFusion
& 0.487 & 0.330 & 0.530 & 0.437 & 0.289 & 0.511 & 0.270 & 0.171 & 0.271 & 0.218 & 0.083 & 0.258 & 0.353 & 0.218 & 0.393 & 265.9 & -- & -- \\
\midrule \multicolumn{19}{@{}l}{\emph{Agentic LLM baselines}} \\
OpenRCA
& 0.081 & 0.081 & 0.081 & 0.045 & 0.045 & 0.045 & 0.057 & 0.057 & 0.057 & 0.046 & 0.046 & 0.046 & 0.057 & 0.057 & 0.057 & 160.8 & 515.9k & 16.5 \\
Flow-of-Action
& 0.460 & \underline{0.400} & 0.540 & 0.733 & 0.733 & 0.733 & \textbf{0.388} & \textbf{0.379} & \underline{0.400} & 0.227 & 0.221 & 0.233 & 0.452 & \underline{0.433} & 0.477 & 180.4 & 115.8k & 13.5 \\
LocaleXpert
& \underline{0.521} & 0.370 & \underline{0.660} & 0.741 & 0.622 & \underline{0.856} & 0.205 & 0.129 & 0.264 & 0.291 & 0.221 & 0.358 & 0.440 & 0.336 & 0.535 & 17.2 & 17.5k & 6.0 \\
mABC
& 0.171 & 0.130 & 0.210 & 0.196 & 0.122 & 0.233 & 0.125 & 0.093 & 0.157 & 0.149 & 0.129 & 0.158 & 0.160 & 0.119 & 0.190 & 174.1 & 103.2k & 49.2 \\
\midrule \multicolumn{19}{@{}l}{\emph{Single-prompt LLM baselines}} \\
RCACopilot
& 0.502 & 0.350 & 0.620 & \underline{0.815} & \underline{0.789} & 0.833 & 0.229 & 0.136 & 0.321 & 0.339 & \underline{0.250} & \underline{0.412} & \underline{0.471} & 0.381 & \underline{0.547} & 3.1 & \underline{13.3k} & \underline{2.0} \\
eARCO
& 0.307 & 0.280 & 0.340 & 0.632 & 0.567 & 0.711 & 0.121 & 0.100 & 0.150 & 0.158 & 0.121 & 0.192 & 0.305 & 0.267 & 0.348 & 6.2 & 19.4k & \textbf{1.0} \\
\midrule
\multicolumn{19}{@{}l}{\emph{Fine-tuned LLMs (reference)}} \\
ThinkFL-8B
& - & - & - & - & - & - & 0.201 & 0.136 & 0.221 & 0.226 & 0.175 & 0.229 & 0.107 & 0.078 & 0.113 & 12.7 & 16.4k & 6.8 \\

FoundRoot-14B
& 0.383 & 0.290 & 0.420 & 0.516 & 0.467 & 0.544 & 0.540 & 0.392 & 0.636  & 0.487 & 0.333 & 0.579  & 0.482 & 0.371 & 0.545 & 78.8 & 18.3k & 1.0 \\
\midrule
\base
& 0.292 & 0.250 & 0.340 & 0.692 & 0.644 & 0.722 & 0.173 & 0.143 & 0.207 & 0.161 & 0.104 & 0.229 & 0.330 & 0.285 & 0.375 & 4.4 & 15.6k & \textbf{1.0} \\
\sysfinal
& \textbf{0.635} & \textbf{0.560} & \textbf{0.730} & \textbf{0.993} & \textbf{0.989} & \textbf{1.000} & \underline{0.379} & \underline{0.314} & \textbf{0.450} & \textbf{0.378} & \textbf{0.317} & \textbf{0.458} & \textbf{0.596} & \textbf{0.545} & \textbf{0.660} & 4.4 & \textbf{12.8k} & \textbf{1.0} \\
\bottomrule
\end{tabular}}
\par\smallskip {\footnotesize ``-'' indicates that the method does not produce scorable root-cause components for the target benchmark and counts as zero in the macro average.} 
\vspace{-2mm}
\end{table*}

We structure the empirical evaluation of the \sys framework on three research questions (RQs):
\begin{itemize}
  \item \textbf{RQ1.} Is the design configuration selected by \sys effective and efficient for RCL in microservices?
  \item \textbf{RQ2.} Which context design decisions does the offline search select, and how much does each contribute?
  \item \textbf{RQ3.} Does the selected \sys design transfer across LLM backbones, and are the results reproducible?

\end{itemize}

\subsection{Experimental setup}
\label{sec:exp-setup}

\noindent\textbf{Datasets.}
We draw incident subsets from five public benchmarks of two web applications, Online Boutique and Train-Ticket (\Cref{tab:pool}): RCAEval-OB (R-OB), AIOps-2022 (A-22), AIOps-2025 (A-25), AegisLab (Aegis), and RCAEval-TT (R-TT). Design selection uses only R-OB, A-22, and A-25. For each of ten random seeds, we construct a stratified 60/40 development--validation split, run the search in \Cref{sec:sequential-selection}, and report results averaged over the splits. The test pool is untouched during design selection and consists of held-out A-22 and A-25 incidents, together with Aegis and R-TT. For the mined-guidance analysis only, we reserve a further 60 A-22 and 60 A-25 incidents, disjoint from all of the above. Raw telemetry contains $0.3$M to $1.5$M records per incident (metric points, spans, and log entries combined), whereas the analyzer artifacts reduce each prompt to $3.2$K (R-OB) to $20.9$K (Aegis) input tokens on average, at most $33$K; prompt length grows with the number of listed entities (on average $68$ in R-TT and $104$ in Aegis, whose prompts list its $49$ services with their pods and hosts).

\noindent\textbf{Metrics.}
Following standard RCL practice~\cite{fang2025rcasurvey,pham2025rcaeval,foundroot2026}, we report mean reciprocal rank (MRR) as the primary effectiveness metric. For an incident, reciprocal rank is the inverse rank of the first correct root-cause entity in the returned list; MRR averages this quantity over incidents. We also report accuracy@1 (A@1) and accuracy@3 (A@3), the fraction of incidents with a correct entity among the first one or three returned candidates. Cost per incident is measured by wall-clock time in seconds, total tokens, the number of LLM calls, and API cost in USD using provider-listed rates. 
For each validation test in the search (\Cref{sec:sequential-selection}), we compare the proposed configuration with the incumbent using a one-sided Wilcoxon signed-rank test at $\alpha=0.05$.


\noindent\textbf{Baselines.}
We compare \sysfinal\ with eleven classical, non-LLM RCL baselines, four agentic LLM-based RCL baselines, and two single-prompt LLM baselines on the held-out test sets. Among the non-LLM baselines, CIRCA~\cite{li2022causal}, RCD~\cite{rcd}, MicroCause~\cite{meng2020localizing}, and BARO~\cite{baro2024} are metric-based causal or statistical localization methods; HeMiRCA~\cite{zhu2024hemirca} is trace-driven and correlates trace anomalies with metrics; and SimpleRCA~\cite{aegislab2026}, Nezha~\cite{yu2023nezha}, PDiagnose~\cite{pdiagnose}, TORAI~\cite{torai}, Eadro~\cite{lee2023eadro}, and DiagFusion~\cite{zhang2023robust} combine metrics, logs, and traces, from alert-count heuristics to learned multimodal fusion. 

The four agentic baselines cover single- and multi-agent RCL workflows. OpenRCA~\cite{openrca2025} has an autonomous tool-augmented agent that writes and runs code to query telemetry and iteratively narrow down the suspect set. Flow-of-Action~\cite{foa2025} follows encoded SRE standard operating procedures to classify, scan, and judge. LocaleXpert~\cite{zhong2026LocaleXpert} renders each modality as natural language for expert agents that collaboratively produce an interpretable ranking. mABC~\cite{mABC2025} aggregates seven agents with a voting mechanism under bounded step limits. The two single-prompt LLM baselines use the same $290$ development and validation incidents as \sys: RCACopilot~\cite{chen2024automatic} retrieves similar historical incidents into the prompt, and eARCO~\cite{goel2025earco} optimizes the instruction of \base and retrieves ten similar incidents as in-context examples. Additionally, we report two fine-tuned LLMs for microservice RCL, FoundRoot~\cite{foundroot2026} (14B) and the agentic model ThinkFL~\cite{thinkfl2025} (8B), for reference.

\noindent\textbf{LLM Configuration.}
Design decisions are selected with two frozen backbones: DeepSeek-V4-Pro~\cite{deepseek_v4_pro}, a larger state-of-the-art model, and Qwen3.5-9B~\cite{qwen3_5_9b}, a smaller open model. All LLM-based methods are compared on Qwen3.5-9B as a shared backbone, so differences reflect the RCL workflow rather than the model; Qwen3.5-9B is served locally with vLLM~\cite{kwon2023efficient} on one NVIDIA H100, which makes latency and token accounting reproducible. To assess backbone sensitivity, we apply the locked \sysfinal configuration without retuning to seven further models through vendor APIs: Kimi-K2.5~\cite{kimi_k25}, GPT-5.4~\cite{openai_gpt54}, GPT-5.4-Mini~\cite{openai_gpt54_mini}, Gemini-3.1-Pro~\cite{gemini_3_1_pro}, Claude-Opus-4.7~\cite{claude_opus_4_7}, GPT-5.6-Luna~\cite{openai_gpt56_luna}, and DeepSeek-V4.1-Flash~\cite{deepseek_v41_flash}. Temperature is $0$ unless an API disables it, with default reasoning effort.

\subsection{RQ1: Overall Effectiveness and Efficiency}
\label{sec:rq-headline}

\noindent\textbf{Overall RCL accuracy.}
On the four held-out test sets (\Cref{tab:headline}), \sysfinal achieves the best macro-average performance across all methods, with $0.596$ MRR, $0.545$ A@1, and $0.660$ A@3. Its average MRR exceeds the strongest external baseline, the single-prompt method RCACopilot, by $+0.125$, the strongest non-LLM baseline, Eadro, by $+0.129$, and the strongest agentic baseline, Flow-of-Action, by $+0.144$. \sysfinal ranks first on Aegis, R-TT, and A-25, and is a close second on A-22, where Flow-of-Action has slightly higher MRR ($0.388$ vs.\ $0.379$) but \sysfinal achieves the best A@3 ($0.450$). The fine-tuned FoundRoot and ThinkFL are trained on labeled incidents from systems that overlap with our test set, but still trail \sysfinal on average. The single-prompt baselines reach $0.471$ (RCACopilot) and $0.305$ (eARCO) average MRR, so retrieving labeled incidents or rewriting instructions without changing the telemetry representation does not close the gap. eARCO even falls below its starting point \base, likely because its optimized instruction overfits the offline incidents.

\noindent\textbf{Effect of the offline search.}
The vanilla \base obtains $0.330$ average MRR, $0.285$ A@1, and $0.375$ A@3, and \sysfinal improves these scores by $+0.266$, $+0.260$, and $+0.285$, with gains on every test set. The largest gains are on Aegis ($+0.343$) and R-TT ($+0.301$), the two benchmarks excluded from selection, so the accepted changes are not specific to the development systems.

\noindent\textbf{Cross-benchmark generalization.}
Aegis and R-TT measure transfer to benchmarks unseen during selection. \sysfinal ranks first on both, improving over the strongest external baseline by $+0.114$ MRR on Aegis (LocaleXpert) and by $+0.178$ on R-TT (RCACopilot). R-TT is nearly saturated ($0.993$ MRR) because many of its fault types have strong metric signals, while its delay and packet-loss faults also need trace-latency evidence: reverting the trace analyzer lowers R-TT MRR to $0.751$ (\Cref{tab:loo-ablation}).

\begin{figure}[t]
\centering
\definecolor{sirclpur}{HTML}{6A5ACD}
\definecolor{sircl0pur}{HTML}{B3A7EC}
\definecolor{extblue}{HTML}{1F77B4}
\definecolor{extgreen}{HTML}{2CA02C}
\definecolor{extorange}{HTML}{FF7F0E}
\definecolor{extbrown}{HTML}{8C564B}
\definecolor{extteal}{HTML}{17BECF}
\definecolor{extpink}{HTML}{E377C2}
\begin{tikzpicture}
\begin{axis}[
    width=\columnwidth, height=0.56\columnwidth,
    enlargelimits=false,
    xmode=log, log basis x=10,
    x dir=reverse,
    xmin=5.5e3, xmax=8e5,
    ymin=0, ymax=0.68,
    xtick={1e4,3e4,1e5,3e5},
    xticklabels={10K,30K,100K,300K},
    ytick={0,0.2,0.4,0.6},
    yticklabel style={/pgf/number format/.cd, fixed, fixed zerofill, precision=1},
    xlabel={Tokens per case (log scale, fewer to the right)},
    ylabel={MRR},
    axis lines*=left,
    axis line style={gray!55, line width=0.5pt},
    x tick style={gray!55}, y tick style={gray!55},
    tick label style={font=\scriptsize},
    label style={font=\footnotesize},
    grid=both,
    major grid style={gray!30, line width=0.4pt},
    minor grid style={gray!12, line width=0.3pt},
    clip=false,
]
\addplot[only marks, mark=diamond*, mark size=3.4pt,
    mark options={draw=black, line width=0.5pt, fill=extblue}]   coordinates {(515859,0.057)};
\node[anchor=south, font=\scriptsize, yshift=3pt] at (axis cs:515859,0.057) {OpenRCA};
\addplot[only marks, mark=diamond*, mark size=3.4pt,
    mark options={draw=black, line width=0.5pt, fill=extgreen}]  coordinates {(115750,0.452)};
\node[anchor=south, font=\scriptsize, yshift=3pt] at (axis cs:115750,0.452) {Flow-of-Action};
\addplot[only marks, mark=diamond*, mark size=3.4pt,
    mark options={draw=black, line width=0.5pt, fill=extbrown}]  coordinates {(103190,0.160)};
\node[anchor=south, font=\scriptsize, yshift=3pt] at (axis cs:103190,0.160) {mABC};
\addplot[only marks, mark=diamond*, mark size=3.4pt,
    mark options={draw=black, line width=0.5pt, fill=extorange}] coordinates {(17465,0.440)};
\node[anchor=east, font=\scriptsize, xshift=-4pt] at (axis cs:17465,0.440) {LocaleXpert};
\addplot[only marks, mark=triangle*, mark size=3.4pt,
    mark options={draw=black, line width=0.5pt, fill=extteal}]   coordinates {(13300,0.471)};
\node[anchor=west, font=\scriptsize, xshift=4pt] at (axis cs:13300,0.471) {RCACopilot};
\addplot[only marks, mark=triangle*, mark size=3.4pt,
    mark options={draw=black, line width=0.5pt, fill=extpink}]   coordinates {(19400,0.305)};
\node[anchor=east, font=\scriptsize, xshift=-4pt] at (axis cs:19400,0.305) {eARCO};
\begin{scope}[shift={(axis cs:15600,0.330)}]
  \filldraw[fill=sircl0pur, draw=black, line width=0.5pt]
    (-1.6pt,-5pt) -- (1.6pt,-5pt) -- (1.6pt,-1.6pt) -- (5pt,-1.6pt) -- (5pt,1.6pt) -- (1.6pt,1.6pt) --
    (1.6pt,5pt) -- (-1.6pt,5pt) -- (-1.6pt,1.6pt) -- (-5pt,1.6pt) -- (-5pt,-1.6pt) -- (-1.6pt,-1.6pt) -- cycle;
\end{scope}
\node[anchor=west, font=\scriptsize\bfseries, xshift=6pt] at (axis cs:15600,0.330) {\base};
\node[star, star points=5, star point ratio=2.2, draw=black, line width=0.6pt,
      fill=sirclpur, inner sep=0pt, minimum size=12pt] at (axis cs:12800,0.596) {};
\node[anchor=west, font=\scriptsize\bfseries, xshift=7pt] at (axis cs:12800,0.596) {\sysfinal};
\end{axis}
\end{tikzpicture}
\vspace{-1.5mm}
\caption{Cost--accuracy tradeoff on the test sets (macro-average MRR vs.\ tokens per case). Diamonds are agentic baselines, triangles are single-prompt baselines, and the plus and star are \base and \sysfinal. Upper right is better.}
\label{fig:pareto_tex}
\end{figure}
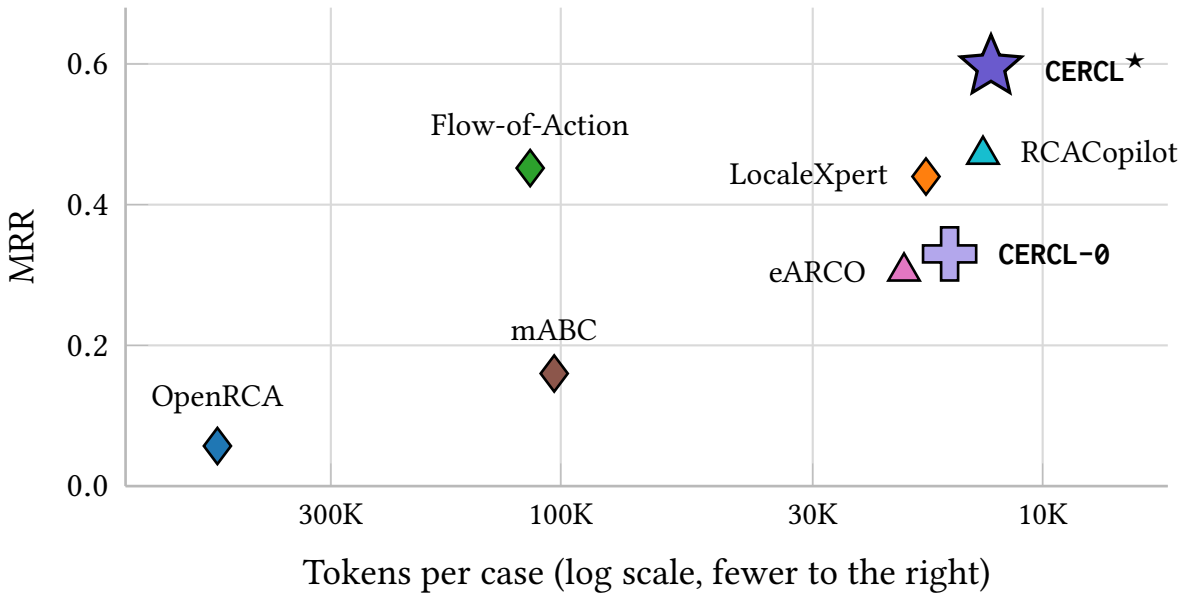

\noindent\textbf{Online efficiency.}
\Cref{fig:pareto_tex} plots average MRR against tokens per case. With one call, $12.8$K tokens, and $4.4$ seconds per case, \sysfinal is more accurate than all LLM-based baselines and uses the fewest tokens. RCACopilot is slightly faster ($3.1$ seconds) but uses two calls and $13.3$K tokens, and eARCO takes $6.2$ seconds and $19.4$K tokens. The agentic baselines require $6.0$ to $49.2$ calls, $17.5$K to $515.9$K tokens, and $17.2$ to $180.4$ seconds per case; even the most token-efficient one, LocaleXpert, uses $6$ calls and $17.5$K tokens for $0.440$ MRR. Some classical methods are faster but less accurate; TORAI runs in $2.0$ seconds per case at $0.429$ MRR.

\begin{table}[t]
\centering\small\setlength{\tabcolsep}{3pt}\renewcommand{\arraystretch}{1.0}
\caption{Cost of the offline stage that produces \sysfinal versus the training of fine-tuned baselines. Fine-tuning costs are estimated from the published training recipes.}
\label{tab:release-cost}
\resizebox{\columnwidth}{!}{%
\begin{tabular}{@{}l r r@{}}
\toprule
\textbf{Offline stage} & \textbf{LLM calls / rollouts} & \textbf{Tokens consumed} \\
\midrule
\sys selection (39 configs, 2 backbones) & 23K & 195M \\
FoundRoot-14B training & 64K & 2.7B \\
ThinkFL-8B training & 240K & 0.72B \\
\bottomrule
\end{tabular}}
\vspace{-2mm}
\end{table}

\noindent\textbf{Cost of the offline stage.}
We compare the offline cost of \sys with the training cost of the fine-tuned baselines, estimated from their published recipes, and find that \sys is more efficient. \Cref{tab:release-cost} reports its calls and tokens: selection evaluates $39$ configurations over $290$ labeled incidents on two backbones; the ten splits reuse the cached per-incident scores and add no calls. This run takes $4.4$ hours and costs about US\$165 at provider-listed rates. By comparison, FoundRoot-14B and ThinkFL-8B train on $14\times$ and $3.7\times$ the tokens of \sys selection, a conservative ratio because each training token also requires a forward and a backward pass. Their trained weights apply only to the fine-tuned backbone.


\subsection{RQ2: Selected Context and Ablation}\label{sec:rq-selection}

\begin{table}[t]
\centering\small\setlength{\tabcolsep}{4pt}\renewcommand{\arraystretch}{0.92}
\caption{\sysfinal ablation on test sets (MRR). The upper block reverts one selected decision to its \base value; the lower block keeps the \sysfinal artifacts and topology and replaces only the LLM call with non-LLM fusion.}
\label{tab:loo-ablation}
\resizebox{\columnwidth}{!}{%
\begin{tabular}{@{} l *{6}{c} @{}}
\toprule
\textbf{Config.} & \textbf{Aegis} & \textbf{R-TT} & \textbf{A-22} & \textbf{A-25} & \textbf{Macro avg.} & \textbf{ $\Delta$ Avg.} \\
\midrule
\sysfinal   & 0.635 & 0.993 & 0.379 & 0.378 & 0.596 & -- \\
\midrule
$\amet$: \fMetZ$\to$\xspace\fMetS      & 0.588 & 0.961 & 0.274 & 0.345 & 0.542 & $-$0.054 \\
$\atrc$: \fTrcL$\to$\xspace\fTrcH      & 0.527 & 0.751 & 0.320 & 0.396 & 0.499 & $-$0.097 \\
$\alog$: \fLogR$\to$\xspace\fLogT      & 0.550 & 0.994 & 0.358 & 0.325 & 0.557 & $-$0.039 \\
$C_R$: \scVerify$\to$\xspace\none  & 0.522 & 0.970 & 0.378 & 0.358 & 0.557 & $-$0.039 \\
\base                       & 0.292 & 0.692 & 0.173 & 0.161 & 0.330 & $-$0.266 \\
\midrule
LLM call$\to$RRF             & 0.574 & 0.649 & 0.338 & 0.344 & 0.476 & $-$0.120 \\
LLM call$\to$PPR & 0.270 & 0.736 & 0.296 & 0.247 & 0.387 & $-$0.209 \\
\bottomrule
\end{tabular}
}
\end{table}

\begin{table*}[t]
\centering\scriptsize\setlength{\tabcolsep}{2.2pt}\renewcommand{\arraystretch}{0.92}
\caption{Comparison across nine LLM backbones on test sets ($^\dagger$used in design selection). \textbf{Best} bold, \underline{second} underlined.}
\label{tab:backbones}
\resizebox{\textwidth}{!}{%
\begin{tabular}{@{} l *{18}{c} @{}}
\toprule
& \multicolumn{3}{c}{\textbf{Aegis} (unseen)} & \multicolumn{3}{c}{\textbf{R-TT} (unseen)} & \multicolumn{3}{c}{\textbf{A-22}} & \multicolumn{3}{c}{\textbf{A-25}} & \multicolumn{3}{c}{\textbf{Macro average}} & \multicolumn{3}{c}{\textbf{Per-case cost}} \\
\cmidrule(lr){2-4}\cmidrule(lr){5-7}\cmidrule(lr){8-10}\cmidrule(lr){11-13}\cmidrule(lr){14-16}\cmidrule(l){17-19}
\textbf{LLM backbone} & MRR & A@1 & A@3 & MRR & A@1 & A@3 & MRR & A@1 & A@3 & MRR & A@1 & A@3 & MRR & A@1 & A@3 & Time (s) & Tokens & \$ \\
\midrule
Qwen3.5-9B$^\dagger$
& 0.635 & \underline{0.560} & 0.730 & \underline{0.993} & \textbf{0.989} & \textbf{1.000} & 0.379 & 0.314 & 0.450 & 0.378 & 0.317 & 0.458 & 0.596 & 0.545 & 0.660 & \textbf{4.4} & 12.8k & \textbf{0.001} \\
DeepSeek-V4-Pro$^\dagger$
& 0.579 & 0.450 & 0.740 & 0.948 & 0.911 & \underline{0.989} & 0.429 & 0.336 & 0.557 & 0.364 & 0.279 & 0.479 & 0.580 & 0.494 & 0.691 & 102.8 & 15.1k & 0.014 \\
DeepSeek-V4.1-Flash
& 0.609 & 0.480 & 0.750 & 0.989 & \textbf{0.989} & \underline{0.989} & 0.513 & 0.414 & \underline{0.636} & \underline{0.419} & \underline{0.333} & \textbf{0.525} & 0.633 & 0.554 & 0.725 & 61.2 & 23.7k & 0.009 \\
Claude-Opus-4.7
& \textbf{0.694} & \textbf{0.590} & \textbf{0.820} & \textbf{0.994} & \textbf{0.989} & \textbf{1.000} & 0.514 & \underline{0.443} & 0.593 & 0.416 & 0.329 & \underline{0.521} & \textbf{0.654} & \textbf{0.588} & 0.733 & 15.2 & 14.9k & 0.267 \\
GPT-5.4
& 0.638 & 0.480 & \underline{0.810} & 0.965 & 0.944 & \underline{0.989} & 0.488 & 0.400 & 0.600 & 0.363 & 0.296 & 0.475 & 0.614 & 0.530 & 0.719 & 43.2 & 13.0k & 0.300 \\
GPT-5.4-Mini
& 0.562 & 0.480 & 0.680 & 0.948 & 0.922 & 0.978 & 0.433 & 0.321 & 0.579 & 0.343 & 0.258 & 0.475 & 0.572 & 0.495 & 0.678 & 33.5 & 13.2k & 0.036 \\
GPT-5.6-Luna
& 0.622 & 0.480 & \underline{0.810} & \textbf{0.994} & \textbf{0.989} & \textbf{1.000} & 0.454 & 0.343 & 0.600 & 0.405 & 0.317 & \textbf{0.525} & 0.619 & 0.532 & \underline{0.734} & \underline{6.7} & \underline{10.6k} & \underline{0.003} \\
Gemini-3.1-Pro
& 0.566 & 0.470 & 0.690 & 0.974 & 0.956 & \textbf{1.000} & \textbf{0.527} & \textbf{0.479} & 0.600 & \textbf{0.435} & \textbf{0.375} & \underline{0.521} & 0.626 & \underline{0.570} & 0.703 & 56.1 & 20.7k & 0.086 \\
Kimi-K2.5
& \underline{0.660} & 0.550 & \underline{0.810} & 0.983 & \underline{0.967} & \textbf{1.000} & \underline{0.516} & 0.393 & \textbf{0.664} & 0.418 & 0.325 & \underline{0.521} & \underline{0.644} & 0.559 & \textbf{0.749} & 19.3 & \textbf{10.4k} & 0.007 \\
\bottomrule
\end{tabular}}
\end{table*}


\noindent\textbf{Selected configuration.}
The offline search accepts four changes and rejects two (\Cref{app:selection}). It first replaces the default analyzers with the metric z-score analyzer \fMetZ, the exclusive span-latency analyzer \fTrcL, and the keyword error-rate analyzer \fLogR, raising per-modality validation MRR from $0.405$ to $0.500$, $0.113$ to $0.419$, and $0.191$ to $0.224$ ($p{<}0.01$ each, \Cref{tab:dd-d1}). These analyzers reduce telemetry to comparable per-candidate scores, whereas the rejected alternatives expose distributions, dependency structures, or text counts that leave more aggregation to the model. The search also adds the verification instruction \scVerify, raising validation MRR from $0.544$ to $0.590$ ($p{<}0.001$). Two development-set gains fail validation: the modality order \mLog--\mTrc--\mMet ($p{=}0.119$) and the literature-derived guidance \cueLit ($p{=}0.147$). The default layout \asmLead already has the highest development score, and masking identifiers with \asmMask lowers development MRR from $0.571$ to $0.464$, so human-readable names help localization in these benchmarks. Reversing the search order or using an equal-budget random search lowers test MRR from $0.596$ to $0.424$ and $0.307$ (\Cref{sec:search-strategy}), supporting the data-flow order, which fixes the evidence before the reasoning instruction.

\noindent\textbf{Post-selection ablation.}
We evaluate the contribution of each selected change on the test set by starting from \sysfinal and reverting one decision at a time to its value in \base (\Cref{tab:loo-ablation}). Each reversion reduces the overall average MRR. The largest drop comes from reverting the trace analyzer from \fTrcL to \fTrcH ($0.596{\to}0.499$), followed by the metric analyzer ($0.596{\to}0.542$). Reverting the log analyzer or removing the verification instruction reduces it to $0.557$, and reverting all four changes (\base) reduces it to $0.330$.

\noindent\textbf{Contribution of LLM inference.}
To evaluate the contribution of the telemetry analyzers and the LLM call, we keep the \sysfinal artifacts and topology and replace only the LLM call with non-LLM fusion (lower block of \Cref{tab:loo-ablation}): reciprocal-rank fusion (RRF) of the three analyzer rankings, and a topology-aware Personalized PageRank (PPR) adapted from Groot~\cite{wang2021groot}. RRF reaches $0.476$ MRR and $0.342$ A@1, and PPR $0.387$ and $0.185$, against $0.596$ and $0.545$ for \sysfinal. The LLM call adds $0.120$ MRR and $0.203$ A@1 over RRF, largest on R-TT ($+0.344$ MRR). RRF alone already beats every non-LLM baseline in MRR (best: Eadro, $0.467$), so the selected evidence and the LLM call both contribute to the accuracy of \sysfinal.
\subsection{RQ3: Transferability and Reproducibility}\label{sec:robustness}

\noindent\textbf{Backbone transferability.}
Without further tuning, \sysfinal reaches $0.572$ (GPT-5.4-Mini) to $0.654$ (Claude-Opus-4.7) macro-average MRR on nine backbones (\Cref{tab:backbones}). Accuracy differs most on A-22 and A-25, whose candidates mix services, pods, and nodes (\Cref{tab:pool}), whereas R-TT stays at or above $0.948$ MRR on every backbone. Cost differs more than accuracy. Under provider-listed prices~\cite{qwen3_5_9b,deepseek_v4_pro,claude_opus_4_7,openai_gpt54,openai_gpt54_mini,gemini_3_1_pro,kimi_k25,openai_gpt56_luna,deepseek_v41_flash}, the locally served Qwen3.5-9B has the lowest latency ($4.4$\,s) and cost ($\$0.001$) per case, whereas Claude-Opus-4.7 adds $0.058$ MRR at $15.2$\,s and $\$0.267$ per case. Token use also varies with how much each model reasons under the same prompt, from $10.4$K (Kimi-K2.5) to $23.7$K (DeepSeek-V4.1-Flash) per case, so a team can choose the backbone by budget and latency without retuning the context.

\noindent\textbf{Agentic baselines on other backbones.}
We additionally rerun the four agentic baselines on GPT-5.6-Luna and DeepSeek-V4.1-Flash, two backbones not used during selection (\Cref{tab:backbone-baselines}). \sysfinal still ranks first on both, $0.048$ MRR above Flow-of-Action on GPT-5.6-Luna and $0.147$ above LocaleXpert on DeepSeek-V4.1-Flash. The locked context is also less sensitive to the backbone than agentic workflows: its MRR varies within $0.037$ across these two backbones and Qwen3.5-9B, against up to $0.286$ for the agentic baselines.

\noindent\textbf{Reproducibility.} The search selects the same configuration, \sysfinal, in all ten random development--validation splits. At inference, ten reruns of \sysfinal with Qwen3.5-9B at temperature $0$ on one H100 GPU give an MRR standard deviation of $0.000$ and identical top-1 predictions for every case.



\section{Related Work}\label{sec:related}

%
%


\noindent\textbf{Non-LLM based RCL.}
Classical microservice RCL applies causal inference or graph analysis to one or more telemetry modalities~\cite{fang2025rcasurvey,zhang2024microservicesurvey,zhanglongAIOPS2025}. 
Metric-based methods rank root causes over causal or dependency graphs through intervention recognition~\cite{li2022causal,rcd}, causal structure discovery~\cite{lin2024root}, or graph traversal~\cite{lin2024root,pdiagnose}.
Trace-based methods apply spectrum analysis to services in anomalous and normal traces~\cite{yu2021microrank,tracerca,microdig}. 
Log-based methods parse logs into templates and detect abnormal event patterns~\cite{drain} or construct causal graphs~\cite{markakisLogsCausalInference2024}.
Multi-modal methods combine these signals through graph-based
propagation analysis~\cite{yu2023nezha,microdig}, learned telemetry
representations~\cite{lee2023eadro}, or
statistical and causal ranking over anomaly patterns~\cite{zhu2024hemirca,torai}.
\sys instead serializes analyzer outputs into one prompt and leaves cross-modal reasoning over the scores, log text, and service names to a single LLM inference.

\noindent\textbf{LLM-based RCL.}
Early studies show that frozen LLMs can diagnose incidents from a single prompt~\cite{ahmed2023recommending,zhang2024automated}, and later systems add context or supervision to that prompt. \emph{RCACopilot}~\cite{chen2024automatic} relies on a database of historical incidents, \emph{COCA}~\cite{li2025coca} incorporates code information, and \emph{LasRCA}~\cite{han2024lasrca} trains a classifier for preliminary analysis using labeled data. More recent work spends more computation per incident, at inference time or through fine-tuning. Agentic systems treat RCL as sequential tool use: \emph{OpenRCA}~\cite{openrca2025} writes and executes code across many turns, while \emph{Flow-of-Action}~\cite{foa2025}, \emph{mABC}~\cite{mABC2025}, \emph{RCAgent}~\cite{rcagent2024}, and \emph{LocaleXpert}~\cite{zhong2026LocaleXpert} assign predefined agent roles in a multi-turn loop, at the cost of many calls per incident. Fine-tuned systems pay a one-time training cost: \emph{FoundRoot}~\cite{foundroot2026} learns structured reasoning through warm-up supervised fine-tuning and dynamic sampling policy optimization. \emph{ThinkFL}~\cite{thinkfl2025} combines fine-tuning with a multi-turn tool-calling loop, but targets individual trace anomalies rather than the system-level incidents considered in \sys. Recent web-systems work evaluates LLMs on distributed-trace analysis in microservice web applications~\cite{zhou2026tracellm}, diagnoses Kubernetes failures with an experience memory and a post-trained model~\cite{sun2026metakube}, and restricts the LLM to proposing log patterns that a deterministic verifier checks, for auditability and low latency~\cite{pei2026smarteye}. In contrast, \sys\ keeps the frozen-model, single-inference setting and systematically engineers that call's context, needing neither tool access to production telemetry nor retraining per backbone.

\noindent\textbf{Systematic context engineering.}
Prompts strongly affect LLM performance~\cite{salinas2024butterfly,mao2025prompts}, and the prompt design space is broad~\cite{zhang2025prompt}: prior work studies instruction placement and long-context effects~\cite{liu2024lostinmiddle,halil2025llmshots}, component ordering~\cite{mao2025prompts}, instruction optimization~\cite{ramnath2025apo}, and context engineering~\cite{mei2025contextengineeringsurvey}. In software engineering, existing studies either refine prompt instructions~\cite{tafreshipour2025prompting} or search over facts to include in the prompt~\cite{parasaram2024fact}. For RCL, eARCO~\cite{goel2025earco} optimizes prompt instructions and retrieves in-context examples from historical incidents, but leaves the telemetry-evidence representation and prompt organization fixed. Configuration search is also used for LLM serving, where SCOOT~\cite{cheng2025scoot} and LaTune~\cite{zhong2026latune} tune inference-engine parameters against service-level objectives. \sys\ instead searches over both instructions and telemetry evidence, accepts each change only after a paired test on held-out incidents, and is, to our knowledge, the first systematic context engineering approach for RCL.

\section{Conclusions}\label{sec:conclusion}

We present \sys, a systematic context engineering framework for single-inference RCL in microservice systems. \sys\ defines the context of one frozen-model call by five typed design decisions, and its offline search accepts a change only when a paired test on validation incidents confirms it. On four held-out test sets, the locked configuration reaches $0.596$ MRR with one call to a 9B open-weight model, $0.125$ above the strongest non-fine-tuned baseline and $0.120$ above non-LLM fusion of the same evidence. With $12.8$K tokens per incident, it is cheaper and faster than every agentic baseline, and it transfers without retuning to unseen benchmarks and nine backbones, seven of them unused in selection. How the telemetry evidence is represented matters more than how the model is instructed to reason, and a lightweight verification instruction further improves the ranking. Future work will add tool calls or follow-up prompts for cases one inference cannot resolve, such as symptoms more anomalous than their origin (\Cref{sec:additional-analysis}) and root causes that no analyzer exposes (\Cref{sec:limitations}). More broadly, our results suggest that when an LLM runs on every incident of a web service, its context is a system artifact that can be specified, tested on held-out incidents, and versioned like any other configuration.

\bibliographystyle{ACM-Reference-Format}
\bibliography{refs}

@article{thinkfl2025,
  title={{ThinkFL}: Self-Refining Failure Localization for Microservice Systems via Reinforcement Fine-Tuning},
  author={Zhang, Lingzhe and Zhai, Yunpeng and Jia, Tong and Duan, Chiming and Yu, Siyu and Gao, Jinyang and Ding, Bolin and Wu, Zhonghai and Li, Ying},
  journal={ACM Transactions on Software Engineering and Methodology},
  volume={35},
  number={9},
  year={2026},
  doi={10.1145/3789262}
}

@inproceedings{foa2025,
  title={{Flow-of-Action}: {SOP} Enhanced {LLM}-Based Multi-Agent System for Root Cause Analysis},
  author={Pei, Changhua and Wang, Zexin and Liu, Fengrui and Li, Zeyan and Liu, Yang and He, Xiao and Kang, Rong and Zhang, Tieying and Chen, Jianjun and Li, Jianhui and others},
  booktitle={Companion Proceedings of the ACM on Web Conference 2025},
  year={2025}
}

@inproceedings{mABC2025,
    title = {m{ABC}: Multi-Agent Blockchain-inspired Collaboration for Root Cause Analysis in Micro-Services Architecture},
    author = {Zhang, Wei  and Guo, Hongcheng  and Yang, Jian  and Tian, Zhoujin  and Zhang, Yi  and Chaoran, Yan  and Li, Zhoujun  and Li, Tongliang  and Shi, Xu  and Zheng, Liangfan  and Zhang, Bo},
    booktitle = {Findings of the Association for Computational Linguistics: EMNLP 2024},
    year = {2024}
}

@inproceedings{rcagent2024,
  title={{RCAgent}: Cloud root cause analysis by autonomous agents with tool-augmented large language models},
  author={Wang, Zefan and Liu, Zichuan and Zhang, Yingying and Zhong, Aoxiao and Wang, Jihong and Yin, Fengbin and Fan, Lunting and Wu, Lingfei and Wen, Qingsong},
  booktitle={Proceedings of the 33rd ACM International Conference on Information and Knowledge Management},
  year={2024}
}

@inproceedings{openrca2025,
  title={{OpenRCA}: Can large language models locate the root cause of software failures?},
  author={Xu, Junjielong and Zhang, Qinan and Zhong, Zhiqing and He, Shilin and Zhang, Chaoyun and Lin, Qingwei and Pei, Dan and He, Pinjia and Zhang, Dongmei and Zhang, Qi},
  booktitle={The Thirteenth International Conference on Learning Representations},
  year={2025}
}

@inproceedings{tracediag2024,
  title={{TraceDiag}: Adaptive, interpretable, and efficient root cause analysis on large-scale microservice systems},
  author={Ding, Ruomeng and Zhang, Chaoyun and Wang, Lu and Xu, Yong and Ma, Minghua and Wu, Xiaomin and Zhang, Meng and Chen, Qingjun and Gao, Xin and Gao, Xuedong and others},
  booktitle={Proceedings of the 31st ACM joint European software engineering conference and symposium on the foundations of software engineering},
  year={2023}
}

@inproceedings{foundroot2026,
  title={FoundRoot: Towards Foundation Model for Root Cause Analysis via Structured Deep Thinking},
  author={Xie, Zhe and Li, Zeyan and He, Xiao and Zhang, Shenglin and Xu, Longlong and Yang, Yuzhuo and Zhang, Tieying and Chen, Jianjun and Shi, Rui and Pei, Dan},
  booktitle = {Proceedings of the 48th IEEE/ACM International Conference on Software Engineering},
  year      = {2026}
}

@article{mei2025contextengineeringsurvey,
  title={A survey of context engineering for large language models},
  author={Mei, Lingrui and Yao, Jiayu and Ge, Yuyao and Wang, Yiwei and Bi, Baolong and Cai, Yujun and Liu, Jiazhi and Li, Mingyu and Li, Zhong-Zhi and Zhang, Duzhen and others},
  journal={arXiv preprint arXiv:2507.13334},
  year={2025}
}

@article{liu2024lostinmiddle,
  title={Lost in the middle: How language models use long contexts},
  author={Liu, Nelson F and Lin, Kevin and Hewitt, John and Paranjape, Ashwin and Bevilacqua, Michele and Petroni, Fabio and Liang, Percy},
  journal={Transactions of the association for computational linguistics},
  year={2024}
}

@inproceedings{goel2025earco,
  title={{eARCO}: Efficient Automated Root Cause Analysis with Prompt Optimization},
  author={Goel, Drishti and Magazine, Raghav and Ghosh, Supriyo and Nambi, Akshay and Deshpande, Prathamesh and Zhang, Xuchao and Bansal, Chetan and Rajmohan, Saravan},
  booktitle={Proceedings of the 41st IEEE/ACM International Conference on Automated Software Engineering},
  pages={3877--3888},
  publisher={ACM},
  year={2026},
  doi={10.1145/3832783.3834477}
}

@article{baro2024,
  title={{BARO}: Robust root cause analysis for microservices via multivariate bayesian online change point detection},
  author={Pham, Luan and Ha, Huong and Zhang, Hongyu},
  journal={Proceedings of the ACM on Software Engineering},
  year={2024}}

@article{torai,
  title={TORAI: Multi-source Root Cause Analysis for Blind Spots in Microservice Service Call Graph}, 
  author={Luan Pham and Huong Ha and Xiuzhen Zhang and Hongyu Zhang},
  year={2026},
  journal={Proceedings of the 34th ACM International Conference on the Foundations of Software Engineering}
}

@article{microdig,
  title={Diagnosing performance issues for large-scale microservice systems with heterogeneous graph},
  author={Tao, Lei and Lu, Xianglin and Zhang, Shenglin and Luan, Jiaqi and Li, Yingke and Li, Mingjie and Li, Zeyan and Yu, Qingyang and Xie, Hucheng and Xu, Ruijie and others},
  journal={IEEE Transactions on Services Computing},
  year={2024}
}

@inproceedings{tracerca,
  title={Practical root cause localization for microservice systems via trace analysis},
  author={Li, Zeyan and Chen, Junjie and Jiao, Rui and Zhao, Nengwen and Wang, Zhijun and Zhang, Shuwei and Wu, Yanjun and Jiang, Long and Yan, Leiqin and Wang, Zikai and others},
  booktitle={2021 IEEE/ACM 29th International Symposium on Quality of Service},
  year={2021}}

@article{rcd,
  title={Root cause analysis of failures in microservices through causal discovery},
  author={Ikram, Azam and Chakraborty, Sarthak and Mitra, Subrata and Saini, Shiv and Bagchi, Saurabh and Kocaoglu, Murat},
  journal={Advances in Neural Information Processing Systems},
  year={2022}
}

@inproceedings{pdiagnose,
  title={Diagnosing performance issues in microservices with heterogeneous data source},
  author={Hou, Chuanjia and Jia, Tong and Wu, Yifan and Li, Ying and Han, Jing},
  booktitle={2021 IEEE Intl Conf on Parallel \& Distributed Processing with Applications, Big Data \& Cloud Computing, Sustainable Computing \& Communications, Social Computing \& Networking},
  year={2021}
}

@inproceedings{drain,
  title={Drain: An online log parsing approach with fixed depth tree},
  author={He, Pinjia and Zhu, Jieming and Zheng, Zibin and Lyu, Michael R},
  booktitle={2017 IEEE international conference on web services},
  year={2017}
}

@article{fang2025rcasurvey,
  title={A Goal-Driven Survey on Root Cause Analysis},
  author={Fang, Aoyang and Yang, Haowen and Dong, Haoze and Lu, Qisheng and Xu, Junjielong and He, Pinjia},
  journal={arXiv preprint arXiv:2510.19593},
  year={2025}
}

@article{zhanglongAIOPS2025,
  title={A survey of {AIOps} in the era of large language models},
  author={Zhang, Lingzhe and Jia, Tong and Jia, Mengxi and Wu, Yifan and Liu, Aiwei and Yang, Yong and Wu, Zhonghai and Hu, Xuming and Yu, Philip and Li, Ying},
  journal={ACM Computing Surveys},
  year={2025}
}

@article{zhang2024microservicesurvey,
  title={Failure diagnosis in microservice systems: A comprehensive survey and analysis},
  author={Zhang, Shenglin and Xia, Sibo and Fan, Wenzhao and Shi, Binpeng and Xiong, Xiao and Zhong, Zhenyu and Ma, Minghua and Sun, Yongqian and Pei, Dan},
  journal={ACM Transactions on Software Engineering and Methodology},
  year={2025}}

@article{aegislab2026,
  title={Rethinking the Evaluation of Microservice RCA with a Fault Propagation-Aware Benchmark},
  author={Fang, Aoyang and Zhang, Songhan and Yang, Yifan and Wu, Haotong and Xu, Junjielong and Wang, Xuyang and Wang, Rui and Wang, Manyi and Lu, Qisheng and He, Pinjia},
  year={2026},
  journal={Proceedings of the 34th ACM International Conference on the Foundations of Software Engineering}
}

@inproceedings{han2024lasrca,
  title={The potential of one-shot failure root cause analysis: Collaboration of the large language model and small classifier},
  author={Han, Yongqi and Du, Qingfeng and Huang, Ying and Wu, Jiaqi and Tian, Fulong and He, Cheng},
  booktitle={Proceedings of the 39th IEEE/ACM International Conference on Automated Software Engineering},
  year={2024}
}

@misc{aiops_2022_dataset,
  title        = {AIOps 2022 Companion Dataset},
  author       = {Zenodo},
  year         = {2026},
  doi          = {10.5281/zenodo.19176851},
  howpublished = {\url{https://zenodo.org/records/19176851}}}

@misc{aiops_2025_dataset,
  title        = {AIOpsChallenge 2025 Dataset},
  author       = {AIOps Benchmark},
  year         = {2025},
  howpublished = {\url{https://www.aiops.cn/gitlab/aiops-live-benchmark/aiopschallenge2025}}
}

@inproceedings{ramnath2025apo,
  title={A systematic survey of automatic prompt optimization techniques},
  author={Ramnath, Kiran and Zhou, Kang and Guan, Sheng and Mishra, Soumya Smruti and Qi, Xuan and Shen, Zhengyuan and Wang, Shuai and Woo, Sangmin and Jeoung, Sullam and Wang, Yawei and others},
  booktitle={Proceedings of the 2025 Conference on Empirical Methods in Natural Language Processing},
  year={2025}
}

@inproceedings{dhuliawala2024chain,
  title={Chain-of-verification reduces hallucination in large language models},
  author={Dhuliawala, Shehzaad and Komeili, Mojtaba and Xu, Jing and Raileanu, Roberta and Li, Xian and Celikyilmaz, Asli and Weston, Jason},
  booktitle={Findings of the association for computational linguistics: ACL 2024},
  year={2024}
}

@article{wei2022chain,
  title={Chain-of-thought prompting elicits reasoning in large language models},
  author={Wei, Jason and Wang, Xuezhi and Schuurmans, Dale and Bosma, Maarten and Xia, Fei and Chi, Ed and Le, Quoc V and Zhou, Denny and others},
  journal={Advances in neural information processing systems},
  year={2022}
}

@article{tian2025gala,
  title={GALA: Can Graph-Augmented Large Language Model Agentic Workflows Elevate Root Cause Analysis?},
  author={Tian, Yifang and Liu, Yaming and Chong, Zichun and Huang, Zihang and Jacobsen, Hans-Arno},
  journal={arXiv preprint arXiv:2508.12472},
  year={2025}
}

@online{qwen3_5_9b,
  title        = {{Qwen3.5-9B} Model Card},
  author       = {Qwen},
  year         = {2026},
  url          = {https://huggingface.co/Qwen/Qwen3.5-9B},
  urldate      = {2026-06-10}
}

@online{kimi_k25,
  title        = {Kimi-K2.5 Model Card},
  author       = {MoonshotAI},
  year         = {2026},
  url          = {https://docs.aws.amazon.com/bedrock/latest/userguide/model-card-moonshot-ai-kimi-k2-5.html},
  urldate      = {2026-06-10}
}

@online{deepseek_v4_pro,
  title        = {DeepSeek-V4-Pro Model Card},
  author       = {DeepSeek},
  year         = {2026},
  url          = {https://api-docs.deepseek.com/quick_start/pricing},
  urldate      = {2026-06-10}
}

@online{openai_gpt54,
  title        = {GPT-5.4 Model Card},
author = {{OpenAI}},
year         = {2026},
  url          = {https://developers.openai.com/api/docs/models/gpt-5.4},
  urldate      = {2026-06-10}
}

@online{gemini_3_1_pro,
  title        = {Gemini-3.1-Pro Model Card},
  author       = {Google},
  year         = {2026},
  url          = {https://ai.google.dev/gemini-api/docs/pricing},
  urldate      = {2026-06-10}
}

@online{openai_gpt54_mini,
  title        = {GPT-5.4-Mini Model Card},
author = {{OpenAI}},
year         = {2026},
  url          = {https://developers.openai.com/api/docs/models/gpt-5.4-mini},
  urldate      = {2026-06-10}
}

@online{claude_opus_4_7,
  title        = {{Claude-Opus-4.7} Model Card},
  author       = {Anthropic},
  year         = {2026},
  url          = {https://www.anthropic.com/news/claude-opus-4-7
},
  urldate      = {2026-06-10}
}

@inproceedings{yu2023nezha,
  title={Nezha: Interpretable fine-grained root causes analysis for microservices on multi-modal observability data},
  author={Yu, Guangba and Chen, Pengfei and Li, Yufeng and Chen, Hongyang and Li, Xiaoyun and Zheng, Zibin},
  booktitle={Proceedings of the 31st ACM joint European software engineering conference and symposium on the foundations of software engineering},
  year={2023}
}

@inproceedings{mao2025prompts,
  title={From prompts to templates: A systematic prompt template analysis for real-world LLMapps},
  author={Mao, Yuetian and He, Junjie and Chen, Chunyang},
  booktitle={Proceedings of the 33rd ACM International Conference on the Foundations of Software Engineering},
  year={2025}
}

@inproceedings{zhang2025prompt,
  title={Why prompt design matters and works: A complexity analysis of prompt search space in {LLMs}},
  author={Zhang, Xiang and Cao, Juntai and You, Chenyu and Ding, Dujian},
  booktitle={Proceedings of the 63rd Annual Meeting of the Association for Computational Linguistics},
  year={2025}
}

@inproceedings{salinas2024butterfly,
  title={The butterfly effect of altering prompts: How small changes and jailbreaks affect large language model performance},
  author={Salinas, Abel and Morstatter, Fred},
  booktitle={Findings of the Association for Computational Linguistics: ACL 2024},
  year={2024}
}

@inproceedings{parasaram2024fact,
author = {Parasaram, Nikhil and Yan, Huijie and Yang, Boyu and Flahy, Zineb and Qudsi, Abriele and Ziaber, Damian and Barr, Earl T. and Mechtaev, Sergey},
title = {The Fact Selection Problem in LLM-Based Program Repair},
year = {2025},
booktitle = {Proceedings of the IEEE/ACM 47th International Conference on Software Engineering},
}

@inproceedings{chen2024automatic,
  title={Automatic Root Cause Analysis via Large Language Models for Cloud Incidents},
  author={Chen, Yinfang and Xie, Huaibing and Ma, Minghua and Kang, Yu and Gao, Xin and Shi, Liu and Cao, Yunjie and Gao, Xuedong and Fan, Hao and Wen, Ming and Zeng, Jun and Ghosh, Supriyo and Zhang, Xuchao and Zhang, Chaoyun and Lin, Qingwei and Rajmohan, Saravan and Zhang, Dongmei and Xu, Tianyin},
  booktitle={Proceedings of the Nineteenth European Conference on Computer Systems},
  pages={674--688},
  publisher={ACM},
  year={2024},
  doi={10.1145/3627703.3629553}
}

@article{zhong2026LocaleXpert,
  title={LLM-Enhanced Failure Localization in Microservices: Integrating Multi-Modal Data and Expert Interpretation},
  author={Zhong, Zhenyu and Fu, Ruowei and Ma, Minghua and Zhang, Shenglin and Sun, Yongqian and Bansal, Chetan and Pei, Dan},
  journal={IEEE Transactions on Services Computing},
  year={2026}}

@inproceedings{ahmed2023recommending,
  title={Recommending root-cause and mitigation steps for cloud incidents using large language models},
  author={Ahmed, Toufique and Ghosh, Supriyo and Bansal, Chetan and Zimmermann, Thomas and Zhang, Xuchao and Rajmohan, Saravan},
  booktitle={2023 IEEE/ACM 45th International Conference on Software Engineering},
  year={2023}}

@inproceedings{li2022causal,
  title={Causal inference-based root cause analysis for online service systems with intervention recognition},
  author={Li, Mingjie and Li, Zeyan and Yin, Kanglin and Nie, Xiaohui and Zhang, Wenchi and Sui, Kaixin and Pei, Dan},
  booktitle={Proceedings of the 28th ACM SIGKDD conference on knowledge discovery and data mining},
  year={2022}
}

@inproceedings{lin2024root,
  title={Root cause analysis in microservice using neural granger causal discovery},
  author={Lin, Cheng-Ming and Chang, Ching and Wang, Wei-Yao and Wang, Kuang-Da and Peng, Wen-Chih},
  booktitle={Proceedings of the AAAI Conference on Artificial Intelligence},
  year={2024}
}

@inproceedings{lee2023eadro,
  title={Eadro: An end-to-end troubleshooting framework for microservices on multi-source data},
  author={Lee, Cheryl and Yang, Tianyi and Chen, Zhuangbin and Su, Yuxin and Lyu, Michael R},
  booktitle={2023 IEEE/ACM 45th International Conference on Software Engineering},
  year={2023}
}

@article{zhu2024hemirca,
  title={HeMiRCA: Fine-grained root cause analysis for microservices with heterogeneous data sources},
  author={Zhu, Zhouruixing and Lee, Cheryl and Tang, Xiaoying and He, Pinjia},
  journal={ACM Transactions on Software Engineering and Methodology},
  year={2024}
}

@inproceedings{yu2021microrank,
  title={{MicroRank}: End-to-end latency issue localization with extended spectrum analysis in microservice environments},
  author={Yu, Guangba and Chen, Pengfei and Chen, Hongyang and Guan, Zijie and Huang, Zicheng and Jing, Linxiao and Weng, Tianjun and Sun, Xinmeng and Li, Xiaoyun},
  booktitle={Proceedings of the Web Conference 2021},
  year={2021}
}

@inproceedings{li2025coca,
author = {Li, Yichen and Wu, Yulun and Liu, Jinyang and Jiang, Zhihan and Chen, Zhuangbin and Yu, Guangba and Lyu, Michael R.},
title = {COCA: Generative Root Cause Analysis for Distributed Systems with Code Knowledge},
year = {2025},
booktitle = {Proceedings of the IEEE/ACM 47th International Conference on Software Engineering},
}

@inproceedings{tafreshipour2025prompting,
  title={Prompting in the wild: An empirical study of prompt evolution in software repositories},
  author={Tafreshipour, Mahan and Imani, Aaron and Huang, Eric and de Almeida, Eduardo Santana and Zimmermann, Thomas and Ahmed, Iftekhar},
  booktitle={Proceedings of the 22nd IEEE/ACM International Conference on Mining Software Repositories},
  year={2025}
}

@online{openai_gpt55,
  title        = {GPT-5.5 Model Card},
  author       = {OpenAI},
  year         = {2026},
  url          = {https://developers.openai.com/api/docs/models/gpt-5.5},
  urldate      = {2026-06-10}
}

@inproceedings{zhang2024automated,
  title={Automated Root Causing of Cloud Incidents using In-Context Learning with {GPT-4}},
  author={Zhang, Xuchao and Ghosh, Supriyo and Bansal, Chetan and Wang, Rujia and Ma, Minghua and Kang, Yu and Rajmohan, Saravan},
  booktitle={Companion Proceedings of the 32nd ACM International Conference on the Foundations of Software Engineering},
  pages={266--277},
  publisher={ACM},
  year={2024},
  doi={10.1145/3663529.3663846}
}

@inproceedings{riddell2026reasoning,
  title={Stalled, Biased, and Confused: Uncovering Reasoning Failures in LLMs for Cloud-Based Root Cause Analysis},
  author={Riddell, Evelien and Riddell, James and Sun, Gengyi and Antkiewicz, Micha{\l} and Czarnecki, Krzysztof},
  booktitle = {Proceedings of the 3rd International Conference on AI Foundation Models and Software Engineering},
  year      = {2026}
}

@article{zhang2023robust,
  title={Robust failure diagnosis of microservice system through multimodal data},
  author={Zhang, Shenglin and Jin, Pengxiang and Lin, Zihan and Sun, Yongqian and Zhang, Bicheng and Xia, Sibo and Li, Zhengdan and Zhong, Zhenyu and Ma, Minghua and Jin, Wa and others},
  journal={IEEE Transactions on Services Computing},
  year={2023}
}

@inproceedings{meng2020localizing,
  title={Localizing failure root causes in a microservice through causality inference},
  author={Meng, Yuan and Zhang, Shenglin and Sun, Yongqian and Zhang, Ruru and Hu, Zhilong and Zhang, Yiyin and Jia, Chenyang and Wang, Zhaogang and Pei, Dan},
  booktitle={2020 IEEE/ACM 28th International Symposium on Quality of Service},
  year={2020},
  organization={IEEE}
}

@article{markakisLogsCausalInference2024,
  title={From logs to causal inference: diagnosing large systems},
  author={Markakis, Markos and Youngmann, Brit and Gao, Trinity and Zhang, Ziyu and Shahout, Rana and Chen, Peter Baile and Liu, Chunwei and Sabek, Ibrahim and Cafarella, Michael},
  journal={Proceedings of the VLDB Endowment},
  year={2024}
}

@inproceedings{kwon2023efficient,
  title={Efficient Memory Management for Large Language Model Serving with PagedAttention},
  author={Woosuk Kwon and Zhuohan Li and Siyuan Zhuang and Ying Sheng and Lianmin Zheng and Cody Hao Yu and Joseph E. Gonzalez and Hao Zhang and Ion Stoica},
  booktitle={Proceedings of the ACM SIGOPS 29th Symposium on Operating Systems Principles},
  year={2023}
}

@inproceedings{wang2021groot,
  title={Groot: An Event-graph-based Approach for Root Cause Analysis in Industrial Settings},
  author={Wang, Hanzhang and Wu, Zhengkai and Jiang, Huai and Huang, Yichao and Wang, Jiamu and Kopru, Selcuk and Xie, Tao},
  booktitle={Proceedings of the 36th IEEE/ACM International Conference on Automated Software Engineering},
  year={2021}
}

@inproceedings{pham2025rcaeval,
  author    = {Pham, Luan and Zhang, Hongyu and Ha, Huong and Salim, Flora and Zhang, Xiuzhen},
  title     = {{RCAEval}: A Benchmark for Root Cause Analysis of Microservice Systems with Telemetry Data},
  booktitle = {Companion Proceedings of the ACM on Web Conference 2025},
  pages     = {777--780},
  publisher = {ACM},
  year      = {2025},
  doi       = {10.1145/3701716.3715290}
}

@inproceedings{zhou2026tracellm,
  author    = {Zhou, Tong and Peng, Xin and Zhang, Jie and Sha, Chaofeng and Zhang, Chenxi and Yuan, Zicheng and Xie, Senyu},
  title     = {{TraceLLM}: Evaluating and Exploring Large Language Models on Trace Analysis in Microservice-based Web Applications},
  booktitle = {Proceedings of the ACM Web Conference 2026},
  pages     = {5120--5131},
  publisher = {ACM},
  year      = {2026},
  doi       = {10.1145/3774904.3792164}
}

@inproceedings{sun2026metakube,
  author    = {Sun, Wei and Wang, Ting and Tian, Xinran and Lan, Wanshun and Feng, Xuhan and Li, Haoyue and Wang, Fangxin},
  title     = {{MetaKube}: An Experience-Aware {LLM} Framework for {Kubernetes} Failure Diagnosis},
  booktitle = {Proceedings of the ACM Web Conference 2026},
  publisher = {ACM},
  year      = {2026}
}

@inproceedings{pei2026smarteye,
  author    = {Pei, Changhua and Cui, Hang and Li, Jingjing and Li, Yuxuan and Liu, Zihan and Liao, Xinyuan and Hu, Cenjie and Wang, Jiabao and Li, Zheyuan and Wang, Zexin and Si, Haotian and Xiang, Ke and Xie, Gaogang and Pei, Dan},
  title     = {Smart Eye: {LLM}-Guided Proposer-Verifier Framework for Industrial-Scale Log Anomaly Detection},
  booktitle = {Proceedings of the ACM Web Conference 2026},
  pages     = {7869--7879},
  publisher = {ACM},
  year      = {2026},
  doi       = {10.1145/3774904.3792804}
}

@inproceedings{halil2025llmshots,
  author    = {Halil, Umut and Huang, Jin and Graux, Damien and Pan, Jeff Z.},
  title     = {{LLM} Shots: Best Fired at System or User Prompts?},
  booktitle = {Companion Proceedings of the ACM on Web Conference 2025},
  pages     = {1605--1613},
  publisher = {ACM},
  year      = {2025},
  doi       = {10.1145/3701716.3717814}
}

@inproceedings{cheng2025scoot,
  author    = {Cheng, Ke and Wang, Zhi and Hu, Wen and Yang, Tiannuo and Li, Jianguo and Zhang, Sheng},
  title     = {{SCOOT}: {SLO}-Oriented Performance Tuning for {LLM} Inference Engines},
  booktitle = {Proceedings of the ACM on Web Conference 2025},
  pages     = {829--839},
  publisher = {ACM},
  year      = {2025},
  doi       = {10.1145/3696410.3714930}
}

@inproceedings{zhong2026latune,
  author    = {Zhong, Siqi and Liu, Mugeng and Shen, Haiyang and Pan, Chongyang and Ma, Yun},
  title     = {{LaTune}: Lightweight and Adaptive Configuration Tuning for {LLM} Inference on Edge Devices},
  booktitle = {Proceedings of the ACM Web Conference 2026},
  pages     = {5404--5414},
  publisher = {ACM},
  year      = {2026},
  doi       = {10.1145/3774904.3792382}
}

@online{openai_gpt56_luna,
  title        = {{GPT-5.6-Luna} Model Card},
  author       = {{OpenAI}},
  year         = {2026},
  url          = {https://developers.openai.com/api/docs/models/gpt-5.6-luna},
  urldate      = {2026-10-24}
}

@online{deepseek_v41_flash,
  title        = {DeepSeek-V4.1-Flash Model Card},
  author       = {DeepSeek},
  year         = {2026},
  url          = {https://huggingface.co/deepseek-ai/DeepSeek-V4.1-Flash},
  urldate      = {2026-10-24}
}

\appendix
\suppressfloats[t]
\crefalias{section}{appendix}
\crefalias{subsection}{subappendix}

\section{Details of the Offline Search}\label{app:selection}

\subsection{Per-Decision Results}
\begin{tablestack}
\begin{table}[t]
\centering\scriptsize\setlength{\tabcolsep}{2.4pt}\renewcommand{\arraystretch}{1.05}
\caption{Telemetry-analysis candidate evaluation. \basecand\ marks \base default; {bold} marks the best development score.}
\label{tab:dd-d1}
\resizebox{\columnwidth}{!}{%
\begin{tabular}{@{}lcccccccccc@{}}
\toprule
& \multicolumn{3}{c}{\textbf{MRR by dataset}} & \multicolumn{3}{c}{\textbf{Qwen3.5-9B}} & \multicolumn{3}{c}{\textbf{DeepSeek-V4-Pro}} & \multicolumn{1}{c}{\textbf{Selection}} \\
\cmidrule(lr){2-4}\cmidrule(lr){5-7}\cmidrule(lr){8-10}\cmidrule(l){11-11}
\textbf{Config} & R-OB & A-22 & A-25 & MRR & A@1 & A@3 & MRR & A@1 & A@3 & Avg.\ MRR \\
\midrule
\multicolumn{11}{@{}l}{\emph{Metric analyzers}} \\
\fMetZ
& 0.976 & 0.369 & 0.244 & 0.482 & 0.411 & 0.560 & 0.577 & 0.524 & 0.624
& \textbf{0.530} \\
\fMetR
& 0.948 & 0.257 & 0.157 & 0.409 & 0.343 & 0.469 & 0.499 & 0.433 & 0.553
& 0.454 \\
\texttt{MET-S}\basecand
& 0.887 & 0.207 & 0.174 & 0.425 & 0.383 & 0.481 & 0.420 & 0.390 & 0.451
& 0.423 \\
\fMetC
& 0.615 & 0.184 & 0.182 & 0.291 & 0.188 & 0.389 & 0.362 & 0.225 & 0.460
& 0.327 \\
\midrule
\multicolumn{11}{@{}l}{\emph{Trace analyzers}} \\
\texttt{TRC-H}\basecand
& 0.221 & 0.054 & 0.042 & 0.116 & 0.079 & 0.155 & 0.096 & 0.055 & 0.134
& 0.106 \\
\fTrcG
& 0.516 & 0.268 & 0.196 & 0.319 & 0.269 & 0.371 & 0.335 & 0.284 & 0.388
& 0.327 \\
\fTrcL
& 0.867 & 0.226 & 0.178 & 0.409 & 0.354 & 0.471 & 0.438 & 0.381 & 0.492
& \textbf{0.424} \\
\fTrcA
& 0.845 & 0.084 & 0.219 & 0.385 & 0.319 & 0.460 & 0.380 & 0.330 & 0.419
& 0.383 \\
\midrule
\multicolumn{11}{@{}l}{\emph{Log analyzers}} \\
\texttt{LOG-T}\basecand
& 0.304 & 0.078 & 0.197 & 0.183 & 0.136 & 0.256 & 0.203 & 0.155 & 0.275
& 0.193 \\
\fLogR
& 0.251 & 0.179 & 0.240 & 0.189 & 0.129 & 0.260 & 0.258 & 0.195 & 0.316
& \textbf{0.223} \\
\fLogF
& 0.154 & 0.168 & 0.243 & 0.165 & 0.145 & 0.187 & 0.211 & 0.153 & 0.247
& 0.188 \\
\fLogB
& 0.215 & 0.166 & 0.212 & 0.141 & 0.127 & 0.156 & 0.254 & 0.185 & 0.304
& 0.197 \\
\bottomrule
\end{tabular}}
\par\smallskip

{\footnotesize \textit{Decision:} validate the selected analyzers against the defaults; accept all three updates ($\amet$: $0.405{\to}0.500$, $p{<}0.001$; $\atrc$: $0.113{\to}0.419$, $p{<}0.001$; $\alog$: $0.191{\to}0.224$, $p{=}0.007$).}


\end{table}

\vspace{3mm}
\begin{table}[t]
\centering\scriptsize\setlength{\tabcolsep}{2.4pt}\renewcommand{\arraystretch}{1.05}
\caption{Modality-sequencing candidate evaluation.}
\label{tab:dd-d2-full}
\resizebox{\columnwidth}{!}{%
\begin{tabular}{@{}lcccccccccc@{}}
\toprule
& \multicolumn{3}{c}{\textbf{MRR by dataset}} & \multicolumn{3}{c}{\textbf{Qwen3.5-9B}} & \multicolumn{3}{c}{\textbf{DeepSeek-V4-Pro}} & \multicolumn{1}{c}{\textbf{Selection}} \\
\cmidrule(lr){2-4}\cmidrule(lr){5-7}\cmidrule(lr){8-10}\cmidrule(l){11-11}
\textbf{Config} & R-OB & A-22 & A-25 & MRR & A@1 & A@3 & MRR & A@1 & A@3 & Avg.\ MRR \\
\midrule

\multicolumn{11}{@{}l}{\emph{Two modalities}} \\
\mMet--\mTrc
& 0.965 & 0.388 & 0.265 & 0.524 & 0.457 & 0.596 & 0.555 & 0.501 & 0.607
& 0.539 \\
\mTrc--\mMet
& 0.959 & 0.380 & 0.262 & 0.497 & 0.418 & 0.587 & 0.570 & 0.525 & 0.603
& 0.534 \\
\mMet--\mLog
& 0.954 & 0.389 & 0.370 & 0.531 & 0.457 & 0.616 & 0.612 & 0.554 & 0.668
& 0.571 \\
\mLog--\mMet
& 0.954 & 0.368 & 0.362 & 0.501 & 0.428 & 0.573 & 0.622 & 0.574 & 0.676
& 0.561 \\
\mTrc--\mLog
& 0.873 & 0.286 & 0.258 & 0.460 & 0.389 & 0.536 & 0.485 & 0.444 & 0.524
& 0.472 \\
\mLog--\mTrc
& 0.885 & 0.270 & 0.278 & 0.467 & 0.381 & 0.561 & 0.488 & 0.432 & 0.549
& 0.477 \\
\midrule
\multicolumn{11}{@{}l}{\emph{Three modalities}} \\
\mMet--\mTrc--\texttt{LOG}\basecand
& 0.971 & 0.401 & 0.340 & 0.545 & 0.474 & 0.626 & 0.596 & 0.541 & 0.648
& 0.571 \\
\mMet--\mLog--\mTrc
& 0.972 & 0.381 & 0.358 & 0.555 & 0.479 & 0.644 & 0.585 & 0.536 & 0.630
& 0.570 \\
\mTrc--\mMet--\mLog
& 0.959 & 0.405 & 0.311 & 0.544 & 0.470 & 0.623 & 0.573 & 0.520 & 0.624
& 0.559 \\
\mTrc--\mLog--\mMet
& 0.931 & 0.340 & 0.314 & 0.494 & 0.406 & 0.590 & 0.563 & 0.510 & 0.607
& 0.528 \\
\mLog--\mMet--\mTrc
& 0.964 & 0.402 & 0.366 & 0.560 & 0.474 & 0.658 & 0.595 & 0.547 & 0.639
& 0.577 \\
\mLog--\mTrc--\mMet
& 0.968 & 0.399 & 0.381 & 0.555 & 0.477 & 0.644 & 0.610 & 0.561 & 0.660
& \textbf{0.583} \\
\bottomrule
\end{tabular}}
\par\smallskip
{\footnotesize \textit{Decision:} validate \code{LOG-TRC-MET} against the default \code{MET-TRC-LOG}; not significant ($0.544{\to}0.563$, $p{=}0.119$), so retain \code{MET-TRC-LOG}.}
\end{table}

\vspace{3mm}
\begin{table}[t]
\centering\scriptsize\setlength{\tabcolsep}{2.4pt}\renewcommand{\arraystretch}{1.05}
\caption{Prompt-layout candidate evaluation.}
\label{tab:dd-d3}
\resizebox{\columnwidth}{!}{%
\begin{tabular}{@{}lcccccccccc@{}}
\toprule
& \multicolumn{3}{c}{\textbf{MRR by dataset}} & \multicolumn{3}{c}{\textbf{Qwen3.5-9B}} & \multicolumn{3}{c}{\textbf{DeepSeek-V4-Pro}} & \multicolumn{1}{c}{\textbf{Selection}} \\
\cmidrule(lr){2-4}\cmidrule(lr){5-7}\cmidrule(lr){8-10}\cmidrule(l){11-11}
\textbf{Config} & R-OB & A-22 & A-25 & MRR & A@1 & A@3 & MRR & A@1 & A@3 & Avg.\ MRR \\
\midrule
\texttt{U-BASE}\basecand
& 0.971 & 0.401 & 0.340 & 0.545 & 0.474 & 0.626 & 0.596 & 0.541 & 0.648
& \textbf{0.571} \\
\asmTail
& 0.970 & 0.399 & 0.338 & 0.552 & 0.482 & 0.634 & 0.586 & 0.533 & 0.634
& 0.569 \\
\asmFlat
& 0.963 & 0.406 & 0.317 & 0.536 & 0.480 & 0.593 & 0.588 & 0.536 & 0.643
& 0.562 \\
\asmTopo
& 0.954 & 0.370 & 0.317 & 0.508 & 0.417 & 0.599 & 0.586 & 0.537 & 0.640
& 0.547 \\
\asmGroup
& 0.975 & 0.370 & 0.254 & 0.477 & 0.404 & 0.553 & 0.589 & 0.543 & 0.629
& 0.533 \\
\asmInline
& 0.979 & 0.394 & 0.280 & 0.507 & 0.453 & 0.558 & 0.595 & 0.556 & 0.624
& 0.551 \\
\asmFuse
& 0.937 & 0.339 & 0.275 & 0.470 & 0.398 & 0.543 & 0.565 & 0.512 & 0.614
& 0.517 \\
\asmMask
& 0.820 & 0.345 & 0.226 & 0.459 & 0.368 & 0.567 & 0.468 & 0.384 & 0.546
& 0.464 \\
\bottomrule
\end{tabular}}
\par\smallskip
{\footnotesize \textit{Decision:} \code{U-BASE} is the development-best candidate and is the \base default; no validation update is needed.}
\end{table}

\end{tablestack}

This appendix reports the development and validation results of each search step, which \Cref{sec:rq-selection} summarizes. In Tables~\ref{tab:dd-d1}--\ref{tab:dd-d5}, \basecand\ marks the \base default, bold marks the best development score $q^\star$, and the note below each table reports the validation decision.

\noindent\textbf{Telemetry analysis.}
The development set selects \fMetZ, \fTrcL, and \fLogR\ (\Cref{tab:dd-d1}), which replace \fMetS, \fTrcH, and \fLogT; validation confirms all three updates ($p{<}0.01$). With the best analyzer per modality, metrics are the strongest standalone signal ($0.530$ MRR), followed by traces ($0.424$) and logs ($0.223$), on both backbones. Within each modality, the selected analyzers reduce telemetry to comparable per-candidate scores, whereas the lower-scoring alternatives expose distributions, dependency structures, or text counts that leave more aggregation to the model. The gap is largest for traces, where \fTrcL\ clearly outperforms the latency histograms of \fTrcH; the log analyzers are closer to one another.

\noindent\textbf{Modality sequencing.}
The highest-scoring development sequence is \mLog--\mTrc--\mMet\ ($0.583$ MRR, \Cref{tab:dd-d2-full}), but its gain over the default \mMet--\mTrc--\mLog\ ($0.571$) is not significant on validation ($p{=}0.119$), so the default is retained. All strong two-modality sequences include \mMet, and the metric-free pairs \mTrc--\mLog and \mLog--\mTrc are the weakest ($0.472$ and $0.477$). Trace evidence is dataset-dependent: compared with \mMet--\mLog, \mMet--\mTrc--\mLog raises R-OB ($0.954$ to $0.971$) and A-22 ($0.389$ to $0.401$) but lowers A-25 ($0.370$ to $0.340$). Order matters less than inclusion: the six three-modality sequences range from $0.528$ to $0.583$, although the lowest, \mTrc--\mLog--\mMet, is significantly below \mLog--\mTrc--\mMet\ on validation ($p{<}0.001$).

\noindent\textbf{Prompt layout.}
The default \asmLead\ has the highest development score ($0.571$ MRR), narrowly above \asmTail\ ($0.569$), so it is retained without validation (\Cref{tab:dd-d3}). Layout matters less than telemetry representation, but some reorganizations reduce accuracy: moving background and output instructions to the system prompt does not help (\asmFlat\ $0.562$, \asmTopo\ $0.547$); grouping and ordering evidence by service lower the MRR of Qwen3.5-9B from $0.545$ to $0.477$ and $0.470$; and \asmMask\ lowers average MRR to $0.464$, so human-readable identifiers help localization in these benchmarks.

\begin{tablestack}
\begin{table}[t]
\centering\scriptsize\setlength{\tabcolsep}{2.4pt}\renewcommand{\arraystretch}{1.05}
\caption{Auxiliary-guidance candidate evaluation.}
\label{tab:dd-d4}
\resizebox{\columnwidth}{!}{%
\begin{tabular}{@{}lcccccccccc@{}}
\toprule
& \multicolumn{3}{c}{\textbf{MRR by dataset}} & \multicolumn{3}{c}{\textbf{Qwen3.5-9B}} & \multicolumn{3}{c}{\textbf{DeepSeek-V4-Pro}} & \multicolumn{1}{c}{\textbf{Selection}} \\
\cmidrule(lr){2-4}\cmidrule(lr){5-7}\cmidrule(lr){8-10}\cmidrule(l){11-11}
\textbf{Config} & R-OB & A-22 & A-25 & MRR & A@1 & A@3 & MRR & A@1 & A@3 & Avg.\ MRR \\
\midrule
\texttt{NONE}\basecand
& 0.971 & 0.401 & 0.340 & 0.545 & 0.474 & 0.626 & 0.596 & 0.541 & 0.648
& 0.571 \\
\cueLit
& 0.976 & 0.434 & 0.325 & 0.551 & 0.497 & 0.609 & 0.606 & 0.562 & 0.649
& \textbf{0.579} \\
\bottomrule
\end{tabular}}
\par\smallskip
{\footnotesize \textit{Decision:} validate \code{HEUR} against \code{NONE}; not significant ($0.544{\to}0.557$, $p{=}0.147$), so retain \code{NONE}.}

\end{table}

\vspace{3mm}
\begin{table}[t]
\centering\scriptsize\setlength{\tabcolsep}{2.4pt}\renewcommand{\arraystretch}{1.05}
\caption{Reasoning-instruction candidate evaluation.}
\label{tab:dd-d5}
\resizebox{\columnwidth}{!}{%
\begin{tabular}{@{}lcccccccccc@{}}
\toprule
& \multicolumn{3}{c}{\textbf{MRR by dataset}} & \multicolumn{3}{c}{\textbf{Qwen3.5-9B}} & \multicolumn{3}{c}{\textbf{DeepSeek-V4-Pro}} & \multicolumn{1}{c}{\textbf{Selection}} \\
\cmidrule(lr){2-4}\cmidrule(lr){5-7}\cmidrule(lr){8-10}\cmidrule(l){11-11}
\textbf{Config} & R-OB & A-22 & A-25 & MRR & A@1 & A@3 & MRR & A@1 & A@3 & Avg.\ MRR \\
\midrule
\texttt{NONE}\basecand
& 0.971 & 0.401 & 0.340 & 0.545 & 0.474 & 0.626 & 0.596 & 0.541 & 0.648
& 0.571 \\
\scThink
& 0.949 & 0.403 & 0.324 & 0.535 & 0.526 & 0.547 & 0.582 & 0.527 & 0.633
& 0.558 \\
\scSteps
& 0.967 & 0.406 & 0.346 & 0.551 & 0.467 & 0.630 & 0.595 & 0.518 & 0.666
& 0.573 \\
\scCite
& 0.950 & 0.460 & 0.361 & 0.574 & 0.513 & 0.645 & 0.607 & 0.534 & 0.685
& 0.590 \\
\texttt{VERIFY}
& 0.974 & 0.485 & 0.384 & 0.588 & 0.531 & 0.669 & 0.641 & 0.584 & 0.717
& \textbf{0.614} \\
\scWalk
& 0.945 & 0.404 & 0.322 & 0.528 & 0.438 & 0.642 & 0.585 & 0.495 & 0.691
& 0.557 \\
\scTriage
& 0.941 & 0.427 & 0.343 & 0.529 & 0.478 & 0.590 & 0.611 & 0.547 & 0.676
& 0.570 \\
\scRot
& 0.944 & 0.389 & 0.303 & 0.521 & 0.497 & 0.547 & 0.569 & 0.492 & 0.645
& 0.545 \\
\bottomrule
\end{tabular}}
\par\smallskip
{\footnotesize \textit{Decision:} validate \code{VERIFY} against \code{NONE}; accept \code{VERIFY} ($0.544{\to}0.590$, $p{<}0.001$).}

\end{table}

\vspace{3mm}
\begin{table}[t]
\centering\footnotesize\setlength{\tabcolsep}{6pt}\renewcommand{\arraystretch}{1.0}
\caption{Selection strategies under the same evaluation budget. Dev.\ is the development selection score; Test is the macro-average test MRR of the selected configuration.}
\label{tab:search-strategy}
\begin{tabular}{@{}l c c@{}}
\toprule
Strategy & Dev.\ MRR & Test MRR \\
\midrule
Equal-budget random search & 0.504 & 0.307 \\
Sequential, reversed order & 0.513 & 0.424 \\
Sequential, data-flow order (\sysfinal) & \textbf{0.614} & \textbf{0.596} \\
\bottomrule
\end{tabular}
\vspace{-2mm}
\end{table}

\end{tablestack}

\noindent\textbf{Auxiliary guidance.}
The literature-derived guidance \cueLit\ raises development MRR from $0.571$ to $0.579$ (\Cref{tab:dd-d4}), but the gain is not significant on validation ($p{=}0.147$), so $C_{\mathrm{G}}=\none$ is retained.

\noindent\textbf{Reasoning instruction.}
\scVerify\ has the highest development score ($0.614$ vs.\ $0.571$ for \none, \Cref{tab:dd-d5}), and validation confirms the update ($0.544$ to $0.590$, $p{<}0.001$). \scCite\ also improves over \none, so grounding candidates in evidence helps, but \scVerify\ additionally checks and revises the top candidate before returning the ranking. Once the telemetry representation is strong, neither another prompt layout nor auxiliary guidance yields a validated gain.

\subsection{Search Order and Random Search}\label{sec:search-strategy}
The single pass may depend on the order of the design variables, so we rerun selection with the order reversed and compare both orders with an equal-budget random search over the same candidate sets (\Cref{tab:search-strategy}). The reversed order and random search select configurations with $0.424$ and $0.307$ test MRR, against $0.596$ for the data-flow order. In the reversed order, the reasoning instruction and layout are chosen on the default analyzers of \base, before the evidence they operate on is fixed (\Cref{sec:sequential-selection}). Development and test scores come from different datasets, so only the test column compares the strategies.

\section{Additional Results}\label{sec:additional-analysis}
\begin{tablestack}
\begin{table}[t]
\centering\footnotesize\setlength{\tabcolsep}{4pt}\renewcommand{\arraystretch}{1.0}
\caption{Transferability to LLM backbones not used during selection. MRR and A@1 are macro averages over the four test sets; calls and tokens are per incident.}
\label{tab:backbone-baselines}
\begin{tabular}{@{}l l c c r r@{}}
\toprule
Backbone & Method & MRR & A@1 & Calls & Tokens \\
\midrule
\multirow{5}{*}{GPT-5.6-Luna}
 & \sysfinal & \textbf{0.619} & \textbf{0.532} & \textbf{1} & \textbf{10.6K} \\
 & Flow-of-Action & 0.571 & 0.530 & 23.8 & 57.0K \\
 & LocaleXpert & 0.322 & 0.225 & 6.0 & 21.4K \\
 & OpenRCA & 0.154 & 0.154 & 16.2 & 532K \\
 & mABC & 0.117 & 0.094 & 33.5 & 49.9K \\
\midrule
\multirow{5}{*}{DeepSeek-V4.1-Flash}
 & \sysfinal & \textbf{0.633} & \textbf{0.554} & \textbf{1} & 23.7K \\
 & LocaleXpert & 0.486 & 0.384 & 6.0 & \textbf{20.9K} \\
 & Flow-of-Action & 0.285 & 0.277 & 19.6 & 176K \\
 & OpenRCA & 0.122 & 0.122 & 16.2 & 625K \\
 & mABC & 0.057 & 0.034 & 34.5 & 50.0K \\
\bottomrule
\end{tabular}
\vspace{-2mm}
\end{table}

\vspace{5mm}
\begin{table}[t]
\centering\scriptsize\setlength{\tabcolsep}{2.4pt}\renewcommand{\arraystretch}{1.05}
\caption{Evaluation of failure-mined auxiliary guidance candidates on the A-22 and A-25 development sets. {Best} in bold.}
\label{tab:mined-cues}
\resizebox{\columnwidth}{!}{%
\begin{tabular}{@{}lccccccccc@{}}
\toprule
& \multicolumn{2}{c}{\textbf{MRR by dataset}} & \multicolumn{3}{c}{\textbf{Qwen3.5-9B}} & \multicolumn{3}{c}{\textbf{DeepSeek-V4-Pro}} & \multicolumn{1}{c}{\textbf{Macro avg.}} \\
\cmidrule(lr){2-3}\cmidrule(lr){4-6}\cmidrule(lr){7-9}\cmidrule(l){10-10}
\textbf{Config.} & A-22 & A-25 & MRR & A@1 & A@3 & MRR & A@1 & A@3 & MRR \\
\midrule
\none
& 0.401 & 0.340 & 0.329 & 0.226 & 0.446 & 0.411 & 0.340 & 0.478
& 0.370 \\
\cueMine
& 0.433 & 0.363 & 0.367 & 0.290 & 0.450 & 0.429 & 0.373 & 0.476
& 0.398 \\
\cueMineAll
& 0.435 & 0.387 & 0.393 & 0.315 & 0.472 & 0.429 & 0.361 & 0.503
& 0.411 \\
\cueMineDuo
& 0.447 & 0.347 & 0.355 & 0.274 & 0.436 & 0.439 & 0.345 & 0.520
& 0.397 \\
\cueMineG
& 0.485 & 0.362 & 0.383 & 0.307 & 0.467 & 0.465 & 0.392 & 0.540
& \textbf{0.424} \\
\bottomrule
\end{tabular}}
\end{table}

\end{tablestack}
\begin{figure}[t]
\centering
\includegraphics[width=0.97\columnwidth]{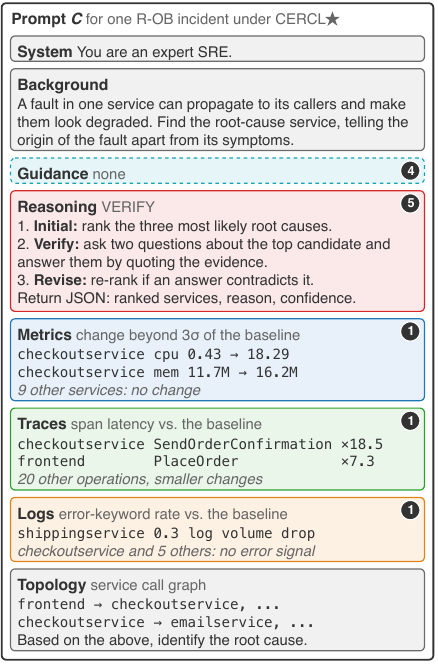}
\vspace{-3mm}
\caption{Example \sysfinal prompt for an R-OB CPU fault in checkoutservice. Colors and numbers match \Cref{fig:design-space}.}
\label{fig:prompt-example}
\vspace{-2mm}
\end{figure}

\noindent\textbf{Prompt example.}
\Cref{fig:prompt-example} shows a condensed \sysfinal prompt for one R-OB incident. The instructions are the same for every incident; only the analyzer artifacts and the call graph change.

\noindent\textbf{Agentic baselines on other backbones.}
\Cref{tab:backbone-baselines} reruns the four agentic baselines and \sysfinal on GPT-5.6-Luna and DeepSeek-V4.1-Flash, two newer backbones not used during selection. \sysfinal ranks first on both ($0.619$ and $0.633$ MRR) with one call per incident. The strongest baseline changes with the backbone: Flow-of-Action reaches $0.571$ on GPT-5.6-Luna but $0.285$ on DeepSeek-V4.1-Flash, LocaleXpert moves the other way ($0.322$ and $0.486$), and their token use changes by up to $3\times$.

\noindent\textbf{Failure analysis.}
We analyze the failures of \sysfinal on Aegis, a hard test benchmark, with Qwen3.5-9B and Claude-Opus-4.7. Claude reduces top-1 errors only from $44$ to $41$, so model scale alone does not explain the remaining failures. Each model returns a brief rationale with its prediction, and GPT-5.4 annotates the rationales of failed cases with the taxonomy of Riddell et al.~\cite{riddell2026reasoning}. Claude reasons more cleanly, with logical-error prevalence dropping from $0.89$ to $0.46$ and misattribution from $0.98$ to $0.61$, but ungrounded claims remain pervasive for both ($1.00$ vs.\ $0.98$). Manual inspection shows a recurring attribution error: when the root cause and downstream services are both anomalous, the model often ranks the component with the larger anomaly higher, even when the call graph indicates that the anomaly is propagated.

\noindent\textbf{Failure-mined guidance.}
Mined guidance is not eligible for $C_G$, because mining uses predictions labeled with ground truth from the target benchmark, but it shows the additional gain available when such labels exist. For each dataset, \cueMine uses DeepSeek-V4-Pro to distill incorrect predictions on $20$ of the reserved cases into at most ten one-sentence diagnostic rules. Three variants change the mining: \cueMineAll uses both correct and incorrect predictions, \cueMineG uses GPT-5.5~\cite{openai_gpt55} as the distiller, and \cueMineDuo uses incorrect predictions from $40$ cases. On the A-22 and A-25 development sets, all variants raise average MRR over \none, from $0.370$ to $0.397$--$0.424$ (\Cref{tab:mined-cues}). The stronger distiller helps most (\cueMineG, $0.424$), mining both correct and incorrect predictions also helps (\cueMineAll, $0.411$ vs.\ $0.398$ for \cueMine), and doubling the failure samples does not (\cueMineDuo, $0.397$). We exclude mined guidance from \sysfinal because it needs labeled predictions from the target benchmark.

\section{Limitations}\label{sec:limitations}

\stitle{Benchmarks and deployment}
The five benchmarks come from controlled fault-injection experiments, which give repeatable telemetry and labels but may not cover the diversity and noise of production incidents. We weight incidents equally rather than by operational frequency, and latencies depend on serving conditions, especially for hosted backbones. Masking identifiers lowers development MRR from $0.571$ to $0.464$ (\Cref{tab:dd-d3}), so systems with opaque naming may see lower accuracy; Aegis and R-TT have unseen names and topology, but not arbitrary naming schemes.

\stitle{Search procedure}
The single pass over finite candidate sets does not guarantee the best configuration in the full design space, and its result depends on \base, the candidates, and the variable order: reversing the order lowers test MRR from $0.596$ to $0.424$ (\Cref{tab:search-strategy}), and we evaluate neither all $5!$ orders nor iterative coordinate search. \sysfinal transfers across backbones but is not shown to be the best configuration for each; a team that commits to one backbone can rerun the search on it.

\stitle{Single inference}
The analyzers bound what one call can see: in $6.5\%$ of the incidents, no analyzer marks the root cause as anomalous, and \sysfinal ranks none of them first. The ranking of the agentic baselines may also change with the backbone, so \Cref{tab:backbone-baselines} reruns them on two more backbones.

\end{document}